\pdfoutput=1
\documentclass[10pt,letterpaper]{article}

\usepackage[T1]{fontenc}
\usepackage[utf8]{inputenc}
\usepackage{lmodern}
\usepackage{textcomp}
\usepackage{upquote}
\usepackage[margin=0.82in]{geometry}
\usepackage{microtype}
\usepackage{amsmath,amssymb}
\usepackage{graphicx}
\usepackage[table]{xcolor}
\usepackage{booktabs}
\usepackage{multirow}
\usepackage{array}
\usepackage{tabularx}
\usepackage{enumitem}
\usepackage{caption}
\usepackage{listings}
\usepackage[hyphens]{url}
\usepackage{cite}
\usepackage{fancyhdr}
\usepackage[colorlinks=true,linkcolor=linkblue,citecolor=linkblue,urlcolor=linkblue,breaklinks=true]{hyperref}

\definecolor{linkblue}{HTML}{1D4ED8}
\definecolor{codebg}{HTML}{F8FAFC}
\definecolor{codeframe}{HTML}{CBD5E1}
\definecolor{codecomment}{HTML}{475569}
\definecolor{mutedtxt}{HTML}{475569}
\definecolor{zerotxt}{HTML}{94A3B8}
\definecolor{sumrow}{HTML}{F1F5F9}
\definecolor{hairline}{HTML}{E2E8F0}
\definecolor{t1low}{HTML}{FFFBEB}
\definecolor{t1mid}{HTML}{FEF3C7}
\definecolor{t1high}{HTML}{FDE2B8}
\definecolor{t1abort}{HTML}{FEE2E2}
\definecolor{aborttxt}{HTML}{991B1B}
\definecolor{p100}{HTML}{CFE8F3}
\definecolor{p75}{HTML}{E4F2F8}
\definecolor{p50}{HTML}{FEF6E0}
\definecolor{p25}{HTML}{FCE8D5}
\definecolor{p0}{HTML}{F9D8D6}
\definecolor{pna}{HTML}{F8FAFC}
\definecolor{stmergedbg}{HTML}{DCFCE7}
\definecolor{stmergedfg}{HTML}{166534}
\definecolor{streviewbg}{HTML}{FEF3C7}
\definecolor{streviewfg}{HTML}{92400E}
\definecolor{stdeferbg}{HTML}{E2E8F0}
\definecolor{stdeferfg}{HTML}{334155}

\newcommand{\swatch}[1]{\raisebox{-0.4pt}{{\setlength{\fboxsep}{0pt}\setlength{\fboxrule}{0.35pt}\fcolorbox{codeframe}{#1}{\rule{0pt}{5.5pt}\rule{5.5pt}{0pt}}}}}
\newcommand{\badge}[3]{{\setlength{\fboxsep}{1.8pt}\colorbox{#1}{\fontsize{6.6}{7.4}\selectfont\sffamily\bfseries\color{#2}#3}}}

\lstdefinestyle{codeblock}{
  basicstyle=\ttfamily\footnotesize,
  backgroundcolor=\color{codebg},
  frame=single,
  rulecolor=\color{codeframe},
  framesep=6pt,
  xleftmargin=6pt,
  xrightmargin=6pt,
  breaklines=true,
  breakatwhitespace=false,
  columns=fullflexible,
  keepspaces=true,
  showstringspaces=false,
  upquote=true,
  commentstyle=\color{codecomment}\itshape,
  morecomment=[l]{\#}
}

\hypersetup{
  pdftitle={Differential Conformance Testing for Semantic Layer Resolution Across Data Catalogs (lookml-conformance)},
  pdfauthor={Joseph Axisa},
  pdfkeywords={LookML, semantic layer, conformance testing, differential testing, data lineage, metadata catalogs}
}

\title{\Large\bfseries Differential Conformance Testing for Semantic Layer Resolution\\Across Data Catalogs (\texttt{lookml-conformance})}
\author{%
  \textbf{Joseph Axisa}\\[2pt]
  \small Google LLC \quad $\cdot$ \quad \href{mailto:josephaxisa@google.com}{\texttt{josephaxisa@google.com}}\\
  \small ORCID: \href{https://orcid.org/0009-0005-4378-0689}{0009-0005-4378-0689}
}
\date{\small December 2026}

\begin{document}
\maketitle
\thispagestyle{plain}

\begin{abstract}
\noindent
Metadata catalogs and orchestrators such as OpenMetadata, DataHub, and Dagster parse Looker's LookML repositories offline to build warehouse-to-dashboard lineage. The three Python tools share a single-file parser, but each re-implements cross-file resolution for model-scoped includes, \texttt{+view} refinements, \texttt{extends}, manifest constants, and \texttt{\$\{view.\allowbreak{}SQL\_\allowbreak{}TABLE\_\allowbreak{}NAME\}} references. When that resolution goes wrong, ingestion usually still succeeds and the catalog records the wrong tables and columns. In 22 public LookML codebases from distinct organizations, selected because their explores use cross-file constructs, OpenMetadata diverged from the reference resolver in all 22 (in 13 only on \texttt{extends:}, which it models as a lineage edge by design), DataHub got views wrong or lost them in 9 to 13 depending on a configuration flag, and Dagster aborted on 9 (on dashboard files, templated or multi-part table names, or a duplicate key). \texttt{lookml-\allowbreak{}conformance} is an Apache-2.0 Python suite that pins these rules down with 41 minimal multi-file cases in eight categories. Every case cites the Looker documentation (81 quotes, re-checked weekly), and the 11 cases the documentation leaves open were confirmed on Looker 26.24.0. Adapters run each tool's own entry point and fill no gaps. Released versions of four tools pass between 19\% and 78\% of applicable cases. Five upstream fixes based on the suite have already been merged and released, with additional pull requests under review and further gaps remaining. The fixtures are plain files that any project can vendor into its CI; the code is at \url{https://github.com/looker-open-source/lookml-conformance}.

\end{abstract}

\vspace{2pt}
\section{Overview}

\subsection{Introduction}\label{sec:intro}

Data catalogs and orchestrators need to know which warehouse tables feed which business intelligence (BI) dashboards~\cite{halevy2016goods,hellerstein2017ground}. In Looker deployments that mapping lives in LookML, a declarative modeling language stored in Git. Rather than query a live Looker instance for every model, platforms including OpenMetadata~\cite{openmetadata2026}, DataHub~\cite{datahub2026}, and Dagster~\cite{dagster2026} clone the LookML repository and parse the \texttt{.lkml} files themselves.

In Python, all three delegate tokenization to the open-source \texttt{lkml} library~\cite{temple2026lkml} (992,361 PyPI downloads in October 2026, excluding mirrors), which turns one \texttt{.lkml} file into a dictionary of syntax blocks. I call single-file syntax parsing Stage 1.

\begin{figure}[tbp]
\centering
\includegraphics[width=0.86\textwidth]{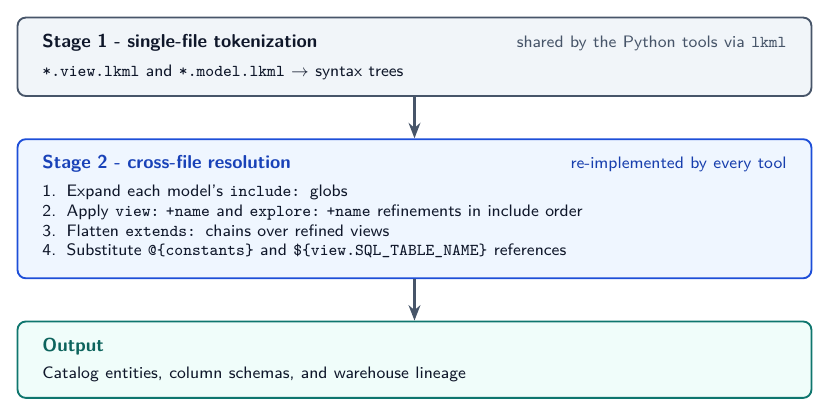}
\caption{Offline LookML ingestion splits into shared single-file parsing (Stage 1) and per-tool cross-file resolution (Stage 2). Every catalog or orchestrator re-implements the four Stage-2 steps.}
\label{fig:1}
\end{figure}

Stage 1 is not enough. Before Looker compiles a query against an explore, it resolves the whole project in four steps (Stage 2, Figure~\ref{fig:1}):

\begin{enumerate}[leftmargin=1.8em,itemsep=2.5pt,topsep=3pt]
  \item \textbf{Model-scoped \texttt{include:} evaluation.} Each \texttt{.model.\allowbreak{}lkml} file declares its own ordered \texttt{include:} globs, including \texttt{//\allowbreak{}project\_\allowbreak{}name/\allowbreak{}...} imports declared in \texttt{manifest.\allowbreak{}lkml}. A view or refinement file that a model's include graph does not reach does not exist in that model.
  \item \textbf{Ordered \texttt{+view} and \texttt{+explore} refinements.} \texttt{view: +orders} is not a new view. It modifies \texttt{orders} in place and in include order. Scalar parameters such as \texttt{sql\_\allowbreak{}table\_\allowbreak{}name} are replaced, \texttt{derived\_\allowbreak{}table} is merged parameter by parameter, fields are merged by name, additive parameters (\texttt{extends}, field \texttt{filters}) are appended, and \texttt{final: yes} blocks later refinements.
  \item \textbf{\texttt{extends:} inheritance.} Views and explores inherit from one or more parents (\texttt{extends: [base\_\allowbreak{}events, audit\_\allowbreak{}fields]}), after refinements on the parents have been applied.
  \item \textbf{Constants and deferred references.} \texttt{@\{schema\_\allowbreak{}name\}} constants and references such as \texttt{SELECT * FROM \$\{upstream\_\allowbreak{}view.\allowbreak{}SQL\_\allowbreak{}TABLE\_\allowbreak{}NAME\}} resolve against the final, refined state of the target view.
\end{enumerate}

\texttt{lkml} stops at Stage 1 by design, so OpenMetadata, DataHub, and Dagster each wrote their own Stage-2 resolver. In JavaScript, \texttt{node-\allowbreak{}lookml-\allowbreak{}parser}~\cite{beltramini2026nlp}, which also powers the Look At Me Sideways (LAMS) linter~\cite{beltramini2026lams}, implements both stages, but Python ingestion workers cannot import it.

When a Stage-2 resolver gets a refinement or an include path wrong, the catalog usually does not notice. Ingestion connectors are built to tolerate partial metadata, so they log a debug line or skip an unrecognized key, exit with status \texttt{0}, and write an incomplete graph. Upstream tables drop out of impact analysis. A view refined from \texttt{staging.\allowbreak{}orders} to \texttt{analytics\_\allowbreak{}prod.\allowbreak{}orders} stays wired to the staging table. Refinement blocks show up in the catalog as extra data models literally named \texttt{+orders}. Dagster is the exception. It fails loudly, aborting the whole repository on one bad file.

This paper makes three contributions:

\begin{enumerate}[leftmargin=1.8em,itemsep=2.5pt,topsep=3pt]
  \item \textbf{A differential study of public LookML codebases} (Section~\ref{sec:empirical}). Of 3,203 independent public repositories with a model file, 403 (12.6\%) use refinements or \texttt{extends:}. In 22 such codebases from distinct organizations (117 models, 4,733 explore views), OpenMetadata diverged from the reference resolver in all 22 (in 13 only on \texttt{extends:}, a design choice), DataHub failed on views in 9 to 13, and Dagster aborted on 9 (on dashboard files, table-name parsing, or a duplicate key); even the reference parser rewrote SQL in 5 (Table~\ref{tab:1} and Section~\ref{sec:method-results}).
  \item \textbf{\texttt{lookml-\allowbreak{}conformance}} (Section~\ref{sec:arch}), 41 minimal multi-file cases backed by 81 automatically re-checked documentation quotes, with 11 boundary cases confirmed against a live Looker instance, order-swapped file layouts, and a zero-fill adapter protocol.
  \item \textbf{A cross-tool evaluation and remediation record} (Section~\ref{sec:eval}), covering baseline scores for four tools, four recurring failure mechanisms, a case where fixing one bug exposed another, and eight upstream pull requests (five merged, two under review, one deferred by the maintainer).
\end{enumerate}

\subsection{Background: Multi-File LookML}\label{sec:background}

A Looker project is a directory of \texttt{.lkml} files that defines a semantic layer over a SQL warehouse. Three constructs matter here:

\begin{itemize}[leftmargin=1.6em,itemsep=2pt,topsep=3pt]
  \item \textbf{\texttt{view}} wraps a warehouse table (\texttt{sql\_\allowbreak{}table\_\allowbreak{}name: schema.\allowbreak{}table ;;}) or a SQL subquery (\texttt{derived\_\allowbreak{}table: \{ sql: SELECT ... ;; \}}) and declares its columns as \texttt{dimension} (group-by attributes) and \texttt{measure} (aggregates).
  \item \textbf{\texttt{explore}} exposes a root view, plus any views joined to it, as a queryable entry point.
  \item \textbf{\texttt{model}} (\texttt{*.model.\allowbreak{}lkml}) defines a namespace for one business domain, pairing a warehouse connection with its explores and the \texttt{include:} globs that bring views into scope.
\end{itemize}

In large organizations, downstream teams rarely edit a base view directly. In hub-and-spoke setups such as Mozilla's public \texttt{looker-hub} and \texttt{looker-\allowbreak{}spoke-\allowbreak{}default} repositories~\cite{mozilla2026looker}, a platform team publishes generated base views and domain teams layer changes on top with refinements (\texttt{view: +orders}) in separate files.

\begin{figure}[htbp]
\centering
\includegraphics[width=\textwidth]{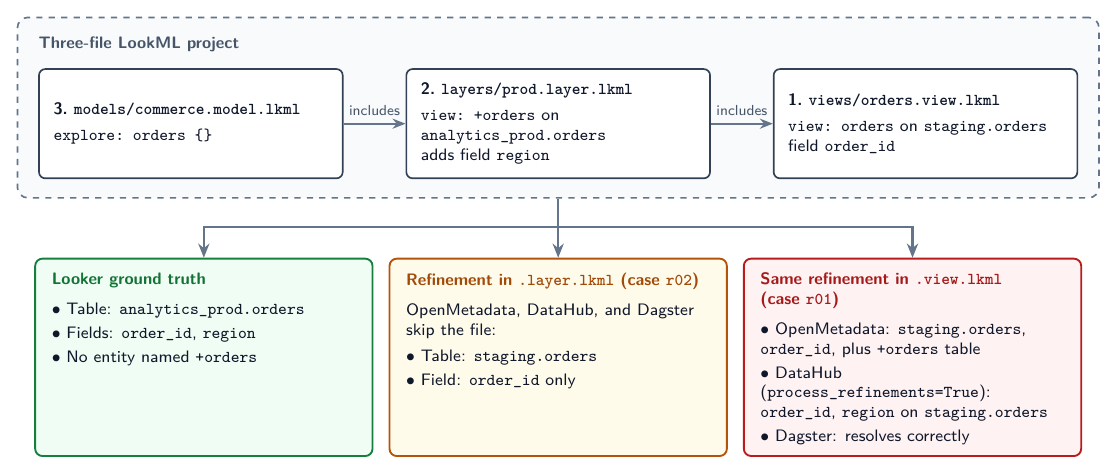}
\caption{Resolution outcomes for the 12-line, three-file project above, in which a refinement changes both the warehouse table (\texttt{staging.\allowbreak{}orders} $\rightarrow$ \texttt{analytics\_\allowbreak{}prod.\allowbreak{}orders}) and the schema (adds \texttt{region}). With the refinement in a \texttt{.layer.\allowbreak{}lkml} file (case \texttt{r02}), all three Python tools skip it. Moved into a \texttt{.view.\allowbreak{}lkml} file (case \texttt{r01}), OpenMetadata and DataHub still get it wrong in different ways.}
\label{fig:2}
\end{figure}

The 12-line, three-file project below and Figure~\ref{fig:2} show what Stage-2 resolution has to produce and where the three Python tools diverge.

\begin{lstlisting}[style=codeblock]
# 1. views/orders.view.lkml
view: orders {
  sql_table_name: staging.orders ;;
  dimension: order_id { primary_key: yes  sql: ${TABLE}.id ;; }
}

# 2. layers/prod.layer.lkml
include: "/views/orders.view.lkml"
view: +orders {
  sql_table_name: analytics_prod.orders ;;
  dimension: region { type: string  sql: ${TABLE}.region_code ;; }
}

# 3. models/commerce.model.lkml
connection: "warehouse"
include: "/layers/prod.layer.lkml"
explore: orders {}
\end{lstlisting}

A Stage-1 parser reads each file in isolation, so it sees \texttt{orders} and \texttt{+orders} as two unrelated blocks. Unless the resolver walks the include chain from \texttt{commerce.\allowbreak{}model.\allowbreak{}lkml} through \texttt{prod.\allowbreak{}layer.\allowbreak{}lkml} to \texttt{orders.\allowbreak{}view.\allowbreak{}lkml} and merges \texttt{+orders} onto \texttt{orders} in include order, the catalog records the wrong table and the wrong columns.

\subsection{Empirical Motivation: Public LookML Codebases}\label{sec:empirical}

The suite grew out of a differential testing study~\cite{mckeeman1998differential,yang2011csmith}. When catalogs ingest real multi-file LookML written by other organizations, how often does their Stage-2 output match a reference resolver? An October 2026 pilot, which covered OpenMetadata only and a different 18-repository selection, is archived in the suite repository (\texttt{study/\allowbreak{}RESULTS.\allowbreak{}md}). This section reports a full re-run of all four tools over 22 organizations.

\subsubsection{Corpus discovery}\label{sec:discovery}

On November 29, 2026, GitHub's repository search reported 7,718 public repositories for \texttt{language:LookML}. A search query returns at most 1,000 results, so I split it by creation date until every slice fit (19 slices) and collected all 7,718. An earlier discovery pass (October 8, 2026) had combined star, recency, topic, keyword, and named-organization queries into a pool of 1,996 repositories; 1,927 of them are in the full enumeration, and I kept the other 69.

Before cloning, I dropped repositories owned by Google or Looker organizations, 1,439 repositories bulk-imported by a single Looker-staff account, forks, and repositories over 200 MB. GitHub refused to serve 314 further repositories, all of 6 KB or less. I shallow-cloned the remaining 5,735 non-Google repositories and measured them with regular expressions (\texttt{study/\allowbreak{}scout/\allowbreak{}measure.\allowbreak{}py}). To spot copies of Google-authored blocks, I compared each repository against 219 repositories from Google's \texttt{looker-\allowbreak{}open-\allowbreak{}source} and \texttt{llooker} organizations (\texttt{study/\allowbreak{}scout/\allowbreak{}google\_\allowbreak{}overlap.\allowbreak{}py}). Post-clone filters excluded 2,532 of the 5,735 cloned repositories:

\begin{itemize}[leftmargin=1.6em,itemsep=2pt,topsep=3pt]
  \item 681 (11.9\%) copies of Google-authored Looker Blocks and 1,346 (23.5\%) copies of Looker demo or training projects (\texttt{thelook}, \texttt{faa}, \texttt{healthcare\_\allowbreak{}demo}, or their view sets).
  \item 40 parser fixtures or tool repositories, 2 synthetic or derivative copies, 1 unnamed repository excluded as an apparent unintended publication of internal company code, and 462 repositories with no usable project (no \texttt{.lkml} files, or no model file).
\end{itemize}

That leaves 3,203 independent repositories with at least one \texttt{.model.\allowbreak{}lkml} file. 2,800 use neither refinements nor \texttt{extends:}; 403 (12.6\%) do. This is prevalence among public repositories, not an estimate for privately hosted LookML. A keyword search across all languages, for LookML kept inside larger repositories, added the 753 most relevant of 4,083 hits but no qualifying codebase. In short, the funnel runs from 7,718 enumerated repositories (plus 69 from the October pool) to 5,735 cloned, 3,203 independent projects, 403 that use refinements or \texttt{extends:}, 238 with explore-reachable Stage-2 views, and 22 selected codebases (Section~\ref{sec:selection}).

\subsubsection{Selecting organizational codebases}\label{sec:selection}

I ran the four-tool evaluation of Section~\ref{sec:method-results} on the 403 candidates (skipping three extra Mozilla repositories) and checked each one's full commit history. 238 had at least one explore-reachable Stage-2 view. I kept a codebase only if it met all of the following:

\begin{enumerate}[leftmargin=1.8em,itemsep=2.5pt,topsep=3pt]
  \item Organizational provenance, shown by a GitHub Organization owner or commits from a company email domain.
  \item At least 3 human authors or at least 6 active months of history.
  \item A repository name that does not mark it as a test, demo, proof of concept, training exercise, or sandbox.
  \item Under 5\% of current LookML lines attributed by \texttt{git blame} to \texttt{looker.\allowbreak{}com} or \texttt{google.\allowbreak{}com} addresses, so the codebase is not Looker-authored.
  \item The strongest repository for its organization, by history and size.
\end{enumerate}

These rules yield 22 codebases from 22 organizations, containing 145 model files (117 with explores whose views resolve) and 4,733 explore-reachable view instances. A view is counted once for each model that exposes it; there are 3,297 distinct views. I left out 23 view instances whose files the Stage-1 parser (\texttt{lkml}) itself rejects (a duplicated key), because they fail before any cross-file resolution.

Seven codebases belong to GitHub Organization accounts and two to company-branded accounts; the paper names those nine. The other 13 are hosted under personal handles but carry commits from a company's email domain. To avoid spotlighting individual handles, Table~\ref{tab:1} labels them with pseudonyms by row number (\texttt{Org-02}, \texttt{Org-03}, and so on) and sector. These labels are not strict anonymization, since all 22 are public repositories analyzed offline and the archived October pilot in \texttt{study/} retains the public repository names from that earlier pass. None of the organizations was contacted, and none participated in or endorsed this work.

The codebases span the public sector (Government of British Columbia; a U.S. state education agency), non-profit infrastructure (Mozilla, with its 3,433-file \texttt{looker-hub}), healthcare and life sciences (a telemedicine provider, a life-sciences revenue software vendor, a municipal HMIS vendor), commerce (social, home-goods, and outdoor-apparel e-commerce; a pharmacy chain; e-commerce CRM software), hospitality (Two Roads Hospitality), media and marketing (Digital i, Fluency Media, a B2B events business), education technology, manufacturing, collaboration software (Mattermost), retail personalization (Qubit), and data consultancies (Joon Solutions, 4 Mile Analytics, an IT consultancy).

\subsubsection{Method and results}\label{sec:method-results}

For each model, I resolved every explore-reachable view using a reference resolver, a file-local baseline, and the three evaluated tools:

\begin{itemize}[leftmargin=1.6em,itemsep=2pt,topsep=3pt]
  \item \textbf{Reference:} \texttt{node-\allowbreak{}lookml-\allowbreak{}parser 9.1.0} (\texttt{study/\allowbreak{}harness/\allowbreak{}oracle\_\allowbreak{}full.\allowbreak{}js}). Manifest constants are substituted into its output, which 9.1.0 does not do itself (suite cases \texttt{c01}, \texttt{c02}), and its \texttt{;}-to-\texttt{;,} rewrite (case \texttt{p01}) is undone.
  \item \textbf{File-local resolver:} reads each \texttt{.view.\allowbreak{}lkml} file on its own, indexes views by name, and substitutes nothing. A view is \textbf{Stage-2} when this resolver disagrees with the reference, so the split does not depend on any evaluated tool.
  \item \textbf{Evaluated tools:} OpenMetadata \texttt{2.0.5.0}, DataHub \texttt{1.7.0.14} (with its default \texttt{process\_\allowbreak{}refinements=False} and with \texttt{True}), and Dagster \texttt{0.29.25}, each at its release from before my fixes and run through the suite's adapters (Section~\ref{sec:adapters}).
\end{itemize}

A view matches when its upstream source (\texttt{sql\_\allowbreak{}table\_\allowbreak{}name} or \texttt{derived\_\allowbreak{}table.\allowbreak{}sql}) and its field set equal the reference. Two adjustments keep the comparison fair. OpenMetadata's released view model has no dimension groups, so its fields are compared without them. DataHub rewrites SQL text for its lineage parser (rendering Liquid templates, removing \texttt{\$\{...\}} references); those rewrites are skipped, while its manifest-constant resolution is kept.

Of the 4,733 views, 3,827 (80.9\%) are Stage-1 and 906 (19.1\%) are Stage-2. Assigning each Stage-2 view one primary construct (in the order constants, refinements, \texttt{extends:}, same name), 469 depend on manifest constants, 197 on refinements, 205 on \texttt{extends:}, and 35 on a view name declared in several files where each model's includes choose a different declaration (case \texttt{m02}). Stage-2 views appear in 80 of the 117 models. Constants account for the most views, but \texttt{extends:} is the most widespread. Stage-2 views involving \texttt{extends:} occur in 18 of the 22 organizations, compared with 5 each for refinements and constants and 4 for same-name declarations.

Pooled counts are dominated by two codebases. Mozilla holds 41.5\% of all view instances, and Mozilla and \texttt{Org-02} together hold 695 of the 906 Stage-2 views (76.7\%); the median organization has 11 Stage-2 views, and nine have four or fewer. I therefore read Table~\ref{tab:1} by organizations affected first. Without the two largest codebases (leaving 2,123 view instances, 211 of them Stage-2), the pattern holds. OpenMetadata diverged in all 20 remaining organizations (in 13 only on \texttt{extends:}, and in 7 involving other constructs), DataHub failed on views in 7 with refinements on (11 with its default flag), and Dagster aborted on 7.

\begin{table}[tbp]
\centering
\caption[OpenMetadata diverged from the reference resolver in all 22 organizations (in 13 only on \texttt{extends:}), DataHub's errors with refinements on cluster in a few codebases, and Dagster aborted on 9 (117 resolved models, 4,733 explore view instances).]{\textbf{OpenMetadata diverged from the reference resolver in all 22 organizations (in 13 only on \texttt{extends:}), DataHub's errors with refinements on cluster in a few codebases, and Dagster aborted on 9 (117 resolved models, 4,733 explore view instances).}\\[2pt]{\normalfont\footnotesize\color{codecomment}(View counts are per model, so a view exposed by several models is counted once in each. Named rows are GitHub Organization or company-branded accounts with pinned commit hashes; repositories under personal handles are labeled by row number. \texttt{ref=True} enables DataHub's \texttt{process\_\allowbreak{}refinements} flag, which is off by default.)}}
\label{tab:1}
\scriptsize
\setlength{\tabcolsep}{2.0pt}
\setlength{\aboverulesep}{0pt}
\setlength{\belowrulesep}{0pt}
\renewcommand{\arraystretch}{1.28}
\begin{tabular}{@{\hspace{2.5pt}}r >{\raggedright\arraybackslash}p{3.04cm} >{\raggedright\arraybackslash}p{2.42cm} >{\centering\arraybackslash}p{2.05cm} >{\centering\arraybackslash}p{2.10cm} >{\centering\arraybackslash}p{2.06cm} >{\centering\arraybackslash}p{2.02cm} >{\centering\arraybackslash}p{2.24cm}@{\hspace{2.5pt}}}
\toprule
\multirow{2}{*}[-10pt]{\textbf{\#}} & \multirow{2}{*}[-10pt]{\shortstack[l]{\textbf{Repository (\texttt{@commit})}\\\textbf{or ID}}} & \multirow{2}{*}[-10pt]{\shortstack[l]{\textbf{Organization}\\\textbf{and sector}}} & \multirow{2}{*}[-21pt]{\smash{\shortstack{\textbf{Views}\\\textbf{(Stage 1 +}\\\textbf{Stage 2)}}}} & \multicolumn{4}{c}{\rule{0pt}{10pt}\textbf{Views wrong, lost, or divergent, percent (count)}} \\[2pt]
\cmidrule(l){5-8}
\addlinespace[2.5pt]
& & & & \shortstack{\textbf{OpenMetadata}\\\texttt{2.0.5.0}$^{*}$} & \shortstack{\textbf{DataHub}\\\texttt{1.7.0.14}\\(default)} & \shortstack{\textbf{DataHub}\\\texttt{1.7.0.14}\\(\texttt{ref=True})} & \shortstack{\textbf{Dagster}\\\texttt{0.29.25}$^{\dagger}$} \\[2.5pt]
\midrule
1 & \texttt{mozilla/\allowbreak{}looker-\allowbreak{}spoke-\allowbreak{}default} (\texttt{469e3e0}) + \texttt{looker-hub} (\texttt{8c1f514}) & Mozilla (non-profit) & 1,965\,\textcolor{mutedtxt}{\fontsize{5.5}{6.6}\selectfont(1,752+213)} & \cellcolor{t1low}10.8\%\,\textcolor{mutedtxt}{\fontsize{5.5}{6.6}\selectfont(213/1,965)} & \cellcolor{t1low}10.1\%\,\textcolor{mutedtxt}{\fontsize{5.5}{6.6}\selectfont(198/1,965)} & \cellcolor{t1low}3.7\%\,\textcolor{mutedtxt}{\fontsize{5.5}{6.6}\selectfont(73/1,965)} & \cellcolor{t1abort}\textcolor{aborttxt}{\textbf{Aborted}$^{\dagger}$} \\
\arrayrulecolor{hairline}\hline\arrayrulecolor{black}
2 & \texttt{Org-02} & Telemedicine provider & 645\,\textcolor{mutedtxt}{\fontsize{5.5}{6.6}\selectfont(163+482)} & \cellcolor{t1low}9.1\%\,\textcolor{mutedtxt}{\fontsize{5.5}{6.6}\selectfont(59/645)} & \cellcolor{t1low}0.2\%\,\textcolor{mutedtxt}{\fontsize{5.5}{6.6}\selectfont(1/645)} & \cellcolor{t1low}0.2\%\,\textcolor{mutedtxt}{\fontsize{5.5}{6.6}\selectfont(1/645)} & \cellcolor{t1abort}\textcolor{aborttxt}{\textbf{Aborted}$^{\dagger}$} \\
\arrayrulecolor{hairline}\hline\arrayrulecolor{black}
3 & \texttt{Org-03} & Social e-commerce & 569\,\textcolor{mutedtxt}{\fontsize{5.5}{6.6}\selectfont(556+13)} & \cellcolor{t1low}2.3\%\,\textcolor{mutedtxt}{\fontsize{5.5}{6.6}\selectfont(13/569)} & \cellcolor{t1low}1.6\%\,\textcolor{mutedtxt}{\fontsize{5.5}{6.6}\selectfont(9/569)} & \cellcolor{t1low}1.6\%\,\textcolor{mutedtxt}{\fontsize{5.5}{6.6}\selectfont(9/569)} & \cellcolor{t1abort}\textcolor{aborttxt}{\textbf{Aborted}$^{\dagger}$} \\
\arrayrulecolor{hairline}\hline\arrayrulecolor{black}
4 & \texttt{Org-04} & Home-goods e-commerce & 321\,\textcolor{mutedtxt}{\fontsize{5.5}{6.6}\selectfont(317+4)} & \cellcolor{t1low}1.2\%\,\textcolor{mutedtxt}{\fontsize{5.5}{6.6}\selectfont(4/321)} & \textcolor{zerotxt}{0\%} & \textcolor{zerotxt}{0\%} & \textcolor{zerotxt}{0\%} \\
\arrayrulecolor{hairline}\hline\arrayrulecolor{black}
5 & \texttt{Org-05} & Life-sciences revenue software & 313\,\textcolor{mutedtxt}{\fontsize{5.5}{6.6}\selectfont(301+12)} & \cellcolor{t1low}3.8\%\,\textcolor{mutedtxt}{\fontsize{5.5}{6.6}\selectfont(12/313)} & \cellcolor{t1high}85.3\%\,\textcolor{mutedtxt}{\fontsize{5.5}{6.6}\selectfont(267/313)} & \cellcolor{t1high}85.3\%\,\textcolor{mutedtxt}{\fontsize{5.5}{6.6}\selectfont(267/313)} & \cellcolor{t1abort}\textcolor{aborttxt}{\textbf{Aborted}$^{\dagger}$} \\
\arrayrulecolor{hairline}\hline\arrayrulecolor{black}
6 & \texttt{mattermost/\allowbreak{}mattermost-\allowbreak{}looker} (\texttt{0fa7e00}) & Mattermost (enterprise collaboration) & 241\,\textcolor{mutedtxt}{\fontsize{5.5}{6.6}\selectfont(239+2)} & \cellcolor{t1low}0.8\%\,\textcolor{mutedtxt}{\fontsize{5.5}{6.6}\selectfont(2/241)} & \cellcolor{t1low}1.2\%\,\textcolor{mutedtxt}{\fontsize{5.5}{6.6}\selectfont(3/241)} & \cellcolor{t1low}1.2\%\,\textcolor{mutedtxt}{\fontsize{5.5}{6.6}\selectfont(3/241)} & \cellcolor{t1abort}\textcolor{aborttxt}{\textbf{Aborted}$^{\dagger}$} \\
\arrayrulecolor{hairline}\hline\arrayrulecolor{black}
7 & \texttt{TwoRoadsHospitalityGH/\allowbreak{}trh\_\allowbreak{}edw} (\texttt{4bf8e1f}) & Two Roads Hospitality (hotels) & 141\,\textcolor{mutedtxt}{\fontsize{5.5}{6.6}\selectfont(130+11)} & \cellcolor{t1low}7.8\%\,\textcolor{mutedtxt}{\fontsize{5.5}{6.6}\selectfont(11/141)} & \textcolor{zerotxt}{0\%} & \textcolor{zerotxt}{0\%} & \textcolor{zerotxt}{0\%} \\
\arrayrulecolor{hairline}\hline\arrayrulecolor{black}
8 & \texttt{Org-08} & Outdoor-apparel e-commerce & 96\,\textcolor{mutedtxt}{\fontsize{5.5}{6.6}\selectfont(92+4)} & \cellcolor{t1low}4.2\%\,\textcolor{mutedtxt}{\fontsize{5.5}{6.6}\selectfont(4/96)} & \textcolor{zerotxt}{0\%} & \textcolor{zerotxt}{0\%} & \textcolor{zerotxt}{0\%} \\
\arrayrulecolor{hairline}\hline\arrayrulecolor{black}
9 & \texttt{bcgov/\allowbreak{}GDX-\allowbreak{}Analytics-\allowbreak{}Looker-\allowbreak{}Snowplow-\allowbreak{}Web-\allowbreak{}Block} (\texttt{d53a6f0}) & Gov. of British Columbia (public sector) & 91\,\textcolor{mutedtxt}{\fontsize{5.5}{6.6}\selectfont(47+44)} & \cellcolor{t1mid}48.4\%\,\textcolor{mutedtxt}{\fontsize{5.5}{6.6}\selectfont(44/91)} & \cellcolor{t1low}6.6\%\,\textcolor{mutedtxt}{\fontsize{5.5}{6.6}\selectfont(6/91)} & \cellcolor{t1low}6.6\%\,\textcolor{mutedtxt}{\fontsize{5.5}{6.6}\selectfont(6/91)} & \textcolor{zerotxt}{0\%} \\
\arrayrulecolor{hairline}\hline\arrayrulecolor{black}
10 & \texttt{Org-10} & B2B events and media & 81\,\textcolor{mutedtxt}{\fontsize{5.5}{6.6}\selectfont(78+3)} & \cellcolor{t1low}3.7\%\,\textcolor{mutedtxt}{\fontsize{5.5}{6.6}\selectfont(3/81)} & \textcolor{zerotxt}{0\%} & \textcolor{zerotxt}{0\%} & \textcolor{zerotxt}{0\%} \\
\arrayrulecolor{hairline}\hline\arrayrulecolor{black}
11 & \texttt{Org-11} & Packaging manufacturer (Mexico) & 44\,\textcolor{mutedtxt}{\fontsize{5.5}{6.6}\selectfont(28+16)} & \cellcolor{t1low}4.5\%\,\textcolor{mutedtxt}{\fontsize{5.5}{6.6}\selectfont(2/44)} & \textcolor{zerotxt}{0\%} & \textcolor{zerotxt}{0\%} & \cellcolor{t1abort}\textcolor{aborttxt}{\textbf{Aborted}$^{\dagger}$} \\
\arrayrulecolor{hairline}\hline\arrayrulecolor{black}
12 & \texttt{Org-12} & U.S. municipal HMIS vendor & 39\,\textcolor{mutedtxt}{\fontsize{5.5}{6.6}\selectfont(10+29)} & \cellcolor{t1high}74.4\%\,\textcolor{mutedtxt}{\fontsize{5.5}{6.6}\selectfont(29/39)} & \cellcolor{t1high}74.4\%\,\textcolor{mutedtxt}{\fontsize{5.5}{6.6}\selectfont(29/39)} & \textcolor{zerotxt}{0\%} & \textcolor{zerotxt}{0\%} \\
\arrayrulecolor{hairline}\hline\arrayrulecolor{black}
13 & \texttt{Org-13} & E-commerce CRM software & 37\,\textcolor{mutedtxt}{\fontsize{5.5}{6.6}\selectfont(36+1)} & \cellcolor{t1low}2.7\%\,\textcolor{mutedtxt}{\fontsize{5.5}{6.6}\selectfont(1/37)} & \textcolor{zerotxt}{0\%} & \textcolor{zerotxt}{0\%} & \textcolor{zerotxt}{0\%} \\
\arrayrulecolor{hairline}\hline\arrayrulecolor{black}
14 & \texttt{Org-14} & U.S. state education agency & 29\,\textcolor{mutedtxt}{\fontsize{5.5}{6.6}\selectfont(28+1)} & \cellcolor{t1low}3.4\%\,\textcolor{mutedtxt}{\fontsize{5.5}{6.6}\selectfont(1/29)} & \textcolor{zerotxt}{0\%} & \textcolor{zerotxt}{0\%} & \textcolor{zerotxt}{0\%} \\
\arrayrulecolor{hairline}\hline\arrayrulecolor{black}
15 & \texttt{Org-15} & Education technology & 23\,\textcolor{mutedtxt}{\fontsize{5.5}{6.6}\selectfont(21+2)} & \cellcolor{t1low}8.7\%\,\textcolor{mutedtxt}{\fontsize{5.5}{6.6}\selectfont(2/23)} & \cellcolor{t1low}8.7\%\,\textcolor{mutedtxt}{\fontsize{5.5}{6.6}\selectfont(2/23)} & \textcolor{zerotxt}{0\%} & \textcolor{zerotxt}{0\%} \\
\arrayrulecolor{hairline}\hline\arrayrulecolor{black}
16 & \texttt{joon-\allowbreak{}solutions/\allowbreak{}Felix-\allowbreak{}the-\allowbreak{}field-\allowbreak{}agent} (\texttt{5262026}) & Joon Solutions (data consultancy) & 18\,\textcolor{mutedtxt}{\fontsize{5.5}{6.6}\selectfont(1+17)} & \cellcolor{t1mid}16.7\%\,\textcolor{mutedtxt}{\fontsize{5.5}{6.6}\selectfont(3/18)} & \cellcolor{t1mid}16.7\%\,\textcolor{mutedtxt}{\fontsize{5.5}{6.6}\selectfont(3/18)} & \textcolor{zerotxt}{0\%} & \cellcolor{t1abort}\textcolor{aborttxt}{\textbf{Aborted}$^{\dagger}$} \\
\arrayrulecolor{hairline}\hline\arrayrulecolor{black}
17 & \texttt{Org-17} & Pharmacy retail chain & 18\,\textcolor{mutedtxt}{\fontsize{5.5}{6.6}\selectfont(1+17)} & \cellcolor{t1high}94.4\%\,\textcolor{mutedtxt}{\fontsize{5.5}{6.6}\selectfont(17/18)} & \textcolor{zerotxt}{0\%} & \textcolor{zerotxt}{0\%} & \textcolor{zerotxt}{0\%} \\
\arrayrulecolor{hairline}\hline\arrayrulecolor{black}
18 & \texttt{Digitali-\allowbreak{}Looker/\allowbreak{}amazon\_\allowbreak{}soda} (\texttt{476f18e}) & Digital i (media analytics) & 17\,\textcolor{mutedtxt}{\fontsize{5.5}{6.6}\selectfont(15+2)} & \cellcolor{t1low}11.8\%\,\textcolor{mutedtxt}{\fontsize{5.5}{6.6}\selectfont(2/17)} & \textcolor{zerotxt}{0\%} & \textcolor{zerotxt}{0\%} & \textcolor{zerotxt}{0\%} \\
\arrayrulecolor{hairline}\hline\arrayrulecolor{black}
19 & \texttt{4mile/\allowbreak{}looker\_\allowbreak{}bqml-\allowbreak{}staging} (\texttt{4c2f0ed}) & 4 Mile Analytics (data consultancy) & 16\,\textcolor{mutedtxt}{\fontsize{5.5}{6.6}\selectfont(5+11)} & \cellcolor{t1high}50.0\%\,\textcolor{mutedtxt}{\fontsize{5.5}{6.6}\selectfont(8/16)} & \cellcolor{t1low}12.5\%\,\textcolor{mutedtxt}{\fontsize{5.5}{6.6}\selectfont(2/16)} & \cellcolor{t1low}12.5\%\,\textcolor{mutedtxt}{\fontsize{5.5}{6.6}\selectfont(2/16)} & \cellcolor{t1abort}\textcolor{aborttxt}{\textbf{Aborted}$^{\dagger}$} \\
\arrayrulecolor{hairline}\hline\arrayrulecolor{black}
20 & \texttt{QubitProducts/\allowbreak{}looker-\allowbreak{}source-\allowbreak{}block} (\texttt{873bc36}) & Qubit (retail personalization) & 13\,\textcolor{mutedtxt}{\fontsize{5.5}{6.6}\selectfont(0+13)} & \cellcolor{t1high}100.0\%\,\textcolor{mutedtxt}{\fontsize{5.5}{6.6}\selectfont(13/13)} & \cellcolor{t1high}100.0\%\,\textcolor{mutedtxt}{\fontsize{5.5}{6.6}\selectfont(13/13)} & \cellcolor{t1high}100.0\%\,\textcolor{mutedtxt}{\fontsize{5.5}{6.6}\selectfont(13/13)} & \cellcolor{t1abort}\textcolor{aborttxt}{\textbf{Aborted}$^{\dagger}$} \\
\arrayrulecolor{hairline}\hline\arrayrulecolor{black}
21 & \texttt{FluencyMedia/\allowbreak{}bc360\_\allowbreak{}marketing} (\texttt{f1b7d2f}) & Fluency Media (digital marketing) & 10\,\textcolor{mutedtxt}{\fontsize{5.5}{6.6}\selectfont(6+4)} & \cellcolor{t1mid}40.0\%\,\textcolor{mutedtxt}{\fontsize{5.5}{6.6}\selectfont(4/10)} & \cellcolor{t1mid}20.0\%\,\textcolor{mutedtxt}{\fontsize{5.5}{6.6}\selectfont(2/10)} & \cellcolor{t1mid}20.0\%\,\textcolor{mutedtxt}{\fontsize{5.5}{6.6}\selectfont(2/10)} & \textcolor{zerotxt}{0\%} \\
\arrayrulecolor{hairline}\hline\arrayrulecolor{black}
22 & \texttt{Org-22} & IT consultancy (public-sector project) & 6\,\textcolor{mutedtxt}{\fontsize{5.5}{6.6}\selectfont(1+5)} & \cellcolor{t1high}83.3\%\,\textcolor{mutedtxt}{\fontsize{5.5}{6.6}\selectfont(5/6)} & \cellcolor{t1high}83.3\%\,\textcolor{mutedtxt}{\fontsize{5.5}{6.6}\selectfont(5/6)} & \textcolor{zerotxt}{0\%} & \textcolor{zerotxt}{0\%} \\
\arrayrulecolor{black}\midrule[0.7pt]
\rowcolor{sumrow}  & \multicolumn{2}{l}{\textbf{Per-organization mean (N = 22)}} & \textcolor{zerotxt}{-} & \textbf{26.5\%} & \textbf{19.1\%} & \textbf{10.5\%} & \textbf{40.9\%} \\
\arrayrulecolor{white}\hline\arrayrulecolor{black}
\rowcolor{sumrow}  & \multicolumn{2}{l}{\textbf{Pooled views (22 orgs, 117 models)}} & \textbf{4,733}\,\textcolor{mutedtxt}{\fontsize{5.5}{6.6}\selectfont(3,827+906)} & \textbf{9.5\%}\,\textcolor{mutedtxt}{\fontsize{5.5}{6.6}\selectfont(452/4,733)} & \textbf{11.4\%}\,\textcolor{mutedtxt}{\fontsize{5.5}{6.6}\selectfont(540/4,733)} & \textbf{7.9\%}\,\textcolor{mutedtxt}{\fontsize{5.5}{6.6}\selectfont(376/4,733)} & \textbf{80.8\%}\,\textcolor{mutedtxt}{\fontsize{5.5}{6.6}\selectfont(3,824/4,733)} \\
\arrayrulecolor{white}\hline\arrayrulecolor{black}
\rowcolor{sumrow}  & \multicolumn{2}{l}{\textbf{Models affected (of 117)}} & \textcolor{zerotxt}{-} & \textbf{63.2\%}\,\textcolor{mutedtxt}{\fontsize{5.5}{6.6}\selectfont(74/117)} & \textbf{40.2\%}\,\textcolor{mutedtxt}{\fontsize{5.5}{6.6}\selectfont(47/117)} & \textbf{25.6\%}\,\textcolor{mutedtxt}{\fontsize{5.5}{6.6}\selectfont(30/117)} & \textbf{65.8\%}\,\textcolor{mutedtxt}{\fontsize{5.5}{6.6}\selectfont(77/117)} \\
\arrayrulecolor{white}\hline\arrayrulecolor{black}
\rowcolor{sumrow}  & \multicolumn{2}{l}{\textbf{Organizations affected (of 22)}} & \textcolor{zerotxt}{-} & \textbf{100.0\%}\,\textcolor{mutedtxt}{\fontsize{5.5}{6.6}\selectfont(22/22)} & \textbf{59.1\%}\,\textcolor{mutedtxt}{\fontsize{5.5}{6.6}\selectfont(13/22)} & \textbf{40.9\%}\,\textcolor{mutedtxt}{\fontsize{5.5}{6.6}\selectfont(9/22)} & \textbf{40.9\%}\,\textcolor{mutedtxt}{\fontsize{5.5}{6.6}\selectfont(9/22)} \\
\arrayrulecolor{black}\bottomrule
\end{tabular}
\par\vspace{4pt}
\begin{minipage}{\textwidth}\scriptsize\raggedright
{\color{codecomment}Cell shading: \swatch{t1low}\,$>$0--14.9\% \quad \swatch{t1mid}\,15--49.9\% \quad \swatch{t1high}\,$\ge$50\% \quad \swatch{t1abort}\,repository aborted (no views emitted).}\\[2pt]
$^{*}$Includes intentional \texttt{extends:} divergences (Section~\ref{sec:threats}); in 13 of the 22 organizations those are OpenMetadata's only differences from the reference.\\[1.5pt]
$^{\dagger}$An unhandled exception in \texttt{dagster-\allowbreak{}looker 0.29.25} aborted \texttt{build\_\allowbreak{}looker\_\allowbreak{}asset\_\allowbreak{}specs()} for the whole repository, so all views in that codebase are counted as lost. The triggers listed below are dashboard files, templated or multi-part \texttt{sql\_\allowbreak{}table\_\allowbreak{}name} values, or a duplicate key (in \texttt{Org-05}, one of the duplicate-key files rejected by \texttt{lkml}; Section~\ref{sec:selection}). Percentages round half to even.
\end{minipage}
\end{table}

Four findings, first seen in an October pilot over a smaller corpus and confirmed in this evaluation, shaped the suite; the name collisions also led to case \texttt{m02}.

\textbf{OpenMetadata misses every Stage-2 refinement, \texttt{extends:}, and name collision.} It diverged from the reference in all 22 organizations and in 74 of 117 models (63.2\%; per-organization mean 80.5\%). All 452 divergent views are Stage-2, with zero errors on Stage-1 views. OpenMetadata matches none of the 437 views whose primary construct is a refinement, \texttt{extends:}, or a view name declared in several files. Manifest constants are the exception. OpenMetadata substitutes them and resolves 454 of the 469 constant-primary views. Of the remaining 15, 9 substituted constants cleanly and missed only \texttt{extends:} (2 in \texttt{Org-11}, 7 in 4 Mile Analytics), 1 (\texttt{field\_\allowbreak{}usage} in Joon Solutions) substituted constants cleanly but extends the refined \texttt{history} view (missing fields from both the base view and \texttt{+history}), 2 missed refinements directly (Joon Solutions), 2 were declared inside a Mattermost model file, and 1 dropped the dot between a backtick-quoted constant and the next constant (4 Mile Analytics, \texttt{model\_\allowbreak{}info}). Because OpenMetadata indexes views by their raw Stage-1 block name, it also stored 195 refinement blocks as standalone data models named \texttt{+view\_\allowbreak{}name} across 5 organizations (155 in Mozilla, 29 in \texttt{Org-12}, 5 in \texttt{Org-22}, 4 in \texttt{Org-15}, and 2 in Joon Solutions). The \texttt{extends:} divergences reflect a design choice. OpenMetadata models \texttt{extends:} as a parent-to-child lineage edge rather than flattening parent fields (Section~\ref{sec:threats}). By actual failure cause, 13 of the 22 organizations diverge only on \texttt{extends:} (the 12 with exclusively \texttt{extends:}-primary misses, including British Columbia where it read the right file for its one shared view name, plus \texttt{Org-11}; in \texttt{Org-05}, one extending view's parent file is also rejected by \texttt{lkml} for a duplicate key); the other 9 miss refinements, cross-model name collisions, model-file declarations, or the 4 Mile constant edge case.

\textbf{DataHub depends on a flag that is off by default, and on model files loading.} With its default \texttt{process\_\allowbreak{}refinements=False}, DataHub gets 540 views wrong (11.4\%), in 47 models across 13 organizations; these include 194 of the 197 Stage-2 views that depend on refinements. With refinements enabled, 376 views (7.9\%) in 30 models across 9 organizations are still wrong:

\begin{itemize}[leftmargin=1.6em,itemsep=2pt,topsep=3pt]
  \item 280 views in models DataHub could not load at all. Six models in \texttt{Org-05} and one in Qubit take their \texttt{connection:} from a model file they include, so DataHub fails with \texttt{KeyError: \textquotesingle{}connection\textquotesingle{}} and loses every view in those models.
  \item 60 views where two models resolve the same view name differently (Mozilla, \texttt{Org-03}, \texttt{Org-02}). DataHub emits one dataset per view name and keeps the first model in path order (\texttt{r03}, \texttt{m01}, \texttt{m02}).
  \item 22 refined views in Mozilla whose view-level \texttt{sql\_\allowbreak{}table\_\allowbreak{}name} or \texttt{derived\_\allowbreak{}table} was dropped, so they stayed on their base table (\texttt{r01}, \texttt{l04}).
  \item 9 \texttt{extends:} views in British Columbia, Fluency Media, and Mozilla (\texttt{e01}, \texttt{e02}).
  \item 5 other views, comprising 2 declared inside a Mattermost model file (\texttt{r14}) and 3 whose cause I did not trace.
\end{itemize}

A single codebase, \texttt{Org-05}, accounts for 267 of the 376.

\textbf{Dagster aborts whole repositories.} OpenMetadata and DataHub log per-file problems and continue. \texttt{dagster-\allowbreak{}looker 0.29.25} aborted \texttt{build\_\allowbreak{}looker\_\allowbreak{}asset\_\allowbreak{}specs()} for the entire repository in 9 of 22 organizations, holding 3,824 of the 4,733 views (80.8\%) and 77 of 117 models:

\begin{itemize}[leftmargin=1.6em,itemsep=2pt,topsep=3pt]
  \item \texttt{TypeError: \textquotesingle{}NoneType\textquotesingle{} object is not iterable} on a commented-out LookML dashboard file (\texttt{Org-02}, \texttt{Org-11}) or one with an empty \texttt{filters:} key (\texttt{Org-03}).
  \item \texttt{ValueError: too many values to unpack (expected 3)} from \texttt{sqlglot.\allowbreak{}to\_\allowbreak{}table()} when \texttt{sql\_\allowbreak{}table\_\allowbreak{}name} has more than three dot-separated parts or is templated (Mattermost, 4 Mile, Qubit).
  \item \texttt{TokenError} from \texttt{sqlglot} when it tokenizes a LookML dashboard string containing an apostrophe, such as a tile titled \texttt{Project\textquotesingle{}s Cost Share} (Mozilla, Joon Solutions).
  \item A \texttt{lkml} \texttt{KeyError} on a duplicated key in one file (\texttt{Org-05}).
\end{itemize}

In the 13 codebases where it did not crash, Dagster resolved every view correctly, including 127 Stage-2 views (91 \texttt{extends:}, 36 refinements). None of those 13 uses manifest constants or puts view refinements outside \texttt{.view.\allowbreak{}lkml} files, so they never reach the constructs behind Dagster's failures on \texttt{c01}, \texttt{c02}, \texttt{r02}, and \texttt{r14} (Table~\ref{tab:3}). Its clean record there shows that these codebases' refinements and \texttt{extends:} avoid the patterns it fails in the suite, not that its resolver is complete.

\textbf{The reference parser mutated SQL.} In 7 view instances across 5 organizations (2 each in Mozilla and \texttt{Org-13}, and 1 each in \texttt{Org-03}, Joon Solutions, and Digital i), \texttt{lkml} kept the SQL string exactly and \texttt{node-\allowbreak{}lookml-\allowbreak{}parser 9.1.0} did not. When a \texttt{sql: ... ;;} block contained a single \texttt{;}, in a SQL comment or a BigQuery JavaScript UDF, the parser split on it and rejoined with a comma, turning \texttt{;} into \texttt{;,} (fixed in PR \texttt{\#43}, released in \texttt{v9.1.1}).

That last finding changed the method. If \texttt{node-\allowbreak{}lookml-\allowbreak{}parser}, the most complete Stage-2 resolver in Table~\ref{tab:3}, rewrote SQL in Mozilla's public codebase, no existing parser could serve as an unchecked oracle. I needed test cases anchored to Looker's own documentation and checkable against a live Looker instance.

\subsection{Implementation and Architecture}\label{sec:arch}

LookML has no published grammar or formal semantics for project assembly. The rules are spread across 17 pages of Looker documentation~\cite{google2026lookml}. Following executable conformance suites such as ECMAScript's Test262~\cite{ecma2026test262} and the JSON Schema Test Suite~\cite{jsonschema2026suite}, \texttt{lookml-\allowbreak{}conformance} turns those prose rules, and the failures seen in the corpus, into small, runnable cases.

\subsubsection{Cases and citation checks}\label{sec:cases}

The suite has 41 cases in 8 categories (Table~\ref{tab:2}).

\begin{table}[tbp]
\centering
\caption[Suite composition by category (30 cases follow from quoted documentation; 11 were settled by observation on Looker).]{\textbf{Suite composition by category (30 cases follow from quoted documentation; 11 were settled by observation on Looker).}}
\label{tab:2}
\footnotesize
\setlength{\tabcolsep}{4.5pt}
\setlength{\aboverulesep}{0pt}
\setlength{\belowrulesep}{0pt}
\renewcommand{\arraystretch}{1.24}
\begin{tabularx}{\textwidth}{@{\hspace{3pt}}l l r r r r >{\raggedright\arraybackslash}X@{\hspace{3pt}}}
\toprule
\multirow{2}{*}[-3pt]{\textbf{Category}} & \multirow{2}{*}[-3pt]{\textbf{Case IDs}} & \multirow{2}{*}[-3pt]{\textbf{Cases}} & \multicolumn{2}{c}{\rule{0pt}{9.5pt}\textbf{Basis}} & \multirow{2}{*}[-3pt]{\shortstack[r]{\textbf{Doc}\\\textbf{quotes}}} & \multirow{2}{*}[-3pt]{\textbf{What the cases test}} \\[1pt]
\cmidrule(lr){4-5}
& & & \rule{0pt}{8.5pt}\textbf{Docs} & \textbf{Obs.$^{*}$} & & \\[2pt]
\midrule
\textbf{Refinements} & \texttt{r01}-\texttt{r14} & 14 & 9 & 5 & 25 & Overriding parameters and adding fields with \texttt{view: +name}, refinements in separate or model files, model-specific refinements, include and in-file order, refining a view before its base definition, updating parameters on fields and \texttt{derived\_\allowbreak{}table} blocks, additive \texttt{filters} on measures, overriding \texttt{dimension\_\allowbreak{}group} \texttt{timeframes}, blocking further refinements with \texttt{final: yes} (\texttt{r10}$^{\dagger}$), refining a nonexistent view (\texttt{r12}$^{\dagger}$) \\
\arrayrulecolor{hairline}\hline\arrayrulecolor{black}
\textbf{Includes} & \texttt{i01}-\texttt{i09} & 9 & 5 & 4 & 17 & Wildcard match order (path order), nested \texttt{include} statements expanded in place, including the same file twice, relative file paths, importing and refining files from other projects (\texttt{//\allowbreak{}project/}), excluding \texttt{imported\_\allowbreak{}projects/} from local wildcards, circular includes, included LookML dashboard files \\
\arrayrulecolor{hairline}\hline\arrayrulecolor{black}
\textbf{Lineage} & \texttt{l01}-\texttt{l05} & 5 & 5 & \textcolor{zerotxt}{0} & 8 & SQL-based derived tables referencing views with \texttt{\$\{view.\allowbreak{}SQL\_\allowbreak{}TABLE\_\allowbreak{}NAME\}}, referencing one derived table from another, querying both a database table and a referenced view, referencing a refined view, native derived tables built with \texttt{explore\_\allowbreak{}source} \\
\arrayrulecolor{hairline}\hline\arrayrulecolor{black}
\textbf{Extends} & \texttt{e01}-\texttt{e04} & 4 & 3 & 1 & 9 & Extending a refined view, combining \texttt{extends} with refinements (additive \texttt{extends}), extending multiple views (last listed wins), overriding base-view fields and parameters \\
\arrayrulecolor{hairline}\hline\arrayrulecolor{black}
\textbf{Syntax} & \texttt{p01}-\texttt{p03} & 3 & 2 & 1 & 6 & Single \texttt{;} inside \texttt{;;} SQL blocks, \texttt{\#} inside SQL blocks (not a LookML comment), ordinary fields named \texttt{errors} or \texttt{info} \\
\arrayrulecolor{hairline}\hline\arrayrulecolor{black}
\textbf{Constants} & \texttt{c01}-\texttt{c02} & 2 & 2 & \textcolor{zerotxt}{0} & 4 & LookML constants (\texttt{@\{name\}}) from \texttt{manifest.\allowbreak{}lkml} in \texttt{sql\_\allowbreak{}table\_\allowbreak{}name} and \texttt{derived\_\allowbreak{}table} SQL \\
\arrayrulecolor{hairline}\hline\arrayrulecolor{black}
\textbf{Explores} & \texttt{x01}-\texttt{x02} & 2 & 2 & \textcolor{zerotxt}{0} & 8 & Associating an explore with a view via \texttt{view\_\allowbreak{}name} alongside an \texttt{explore: +name} refinement, using \texttt{from} on explores and joins \\
\arrayrulecolor{hairline}\hline\arrayrulecolor{black}
\textbf{Model scope} & \texttt{m01}-\texttt{m02} & 2 & 2 & \textcolor{zerotxt}{0} & 4 & Keeping refinements scoped to models that include them; allowing two models to each include their own view of the same name (\texttt{m02}) \\
\arrayrulecolor{black}\midrule[0.7pt]
\rowcolor{sumrow} \textbf{Total} &  & \textbf{41} & \textbf{30} & \textbf{11} & \textbf{81} & \textbf{17 documentation pages} \\
\arrayrulecolor{black}\bottomrule
\end{tabularx}
\par\vspace{4pt}
\begin{minipage}{\textwidth}\scriptsize\raggedright
$^{*}$All 41 cases are \texttt{confirmed}. The 11 observation-based cases (\texttt{r06}, \texttt{r07}, \texttt{r10}, \texttt{r11}, \texttt{r12}, \texttt{i01}, \texttt{i02}, \texttt{i03}, \texttt{i08}, \texttt{e01}, \texttt{p01}) were checked on Looker 26.24.0 on 2026-11-24 (Section~\ref{sec:basis}).\\[1.5pt]
$^{\dagger}$Marked \texttt{invalid\_\allowbreak{}in\_\allowbreak{}looker: true}, meaning Looker rejects the explore with validator errors.
\end{minipage}
\end{table}

Each case lives in \texttt{cases/\allowbreak{}\textless{}category\textgreater{}/\allowbreak{}\textless{}id\textgreater{}/} and contains:

\begin{enumerate}[leftmargin=1.8em,itemsep=2.5pt,topsep=3pt]
  \item A minimal LookML project (\texttt{project/}) with only the files needed to trigger one rule, using 2 to 6 \texttt{.lkml} files (39 of 41 cases use 2 to 4) totaling 10 to 29 lines.
  \item A \texttt{case.\allowbreak{}json} manifest with the rule statement, verbatim documentation quotes and their section URLs, the confirmation \texttt{status} and \texttt{basis} (with structured \texttt{observations} for observation-based cases), and the expected output per model. That output lists views (with \texttt{sql\_\allowbreak{}table\_\allowbreak{}name}, \texttt{derived\_\allowbreak{}table}, field names and parameters, \texttt{extends}, and \texttt{upstream\_\allowbreak{}tables}), explores and joins, names no model may expose (\texttt{+orders}, \texttt{ghost}), and an \texttt{invalid\_\allowbreak{}in\_\allowbreak{}looker} flag for projects Looker itself rejects.
\end{enumerate}

To catch documentation drift, \texttt{lookml-\allowbreak{}conformance check-\allowbreak{}citations} fetches the 17 cited pages, normalizes whitespace, and checks that all 81 quotes still appear word for word. A GitHub Actions workflow runs it every Monday.

\subsubsection{Documentation-based and observation-based cases}\label{sec:basis}

Of the 41 cases, 30 follow directly from the quoted pages. The other 11 test boundary conditions the documentation leaves open. They cover a refinement included before its base view (\texttt{r06}), a field refinement that sets only \texttt{label:} (\texttt{r07}), refining after \texttt{final: yes} (\texttt{r10}), refining \texttt{derived\_\allowbreak{}table} without restating \texttt{sql:} (\texttt{r11}), a refinement with no base view (\texttt{r12}), wildcard include order (\texttt{i01}), nested includes (\texttt{i02}), a file included twice (\texttt{i03}), include cycles (\texttt{i08}), \texttt{extends:} over a refined parent (\texttt{e01}), and a lone \texttt{;} inside a SQL block (\texttt{p01}).

These 11 started as \texttt{provisional}, each with its open question recorded. On November 24, 2026, I ran them against a Looker 26.24.0 instance with a BigQuery connection, using the suite's Looker adapter (\texttt{python -\allowbreak{}m lookml\_\allowbreak{}conformance.\allowbreak{}adapters.\allowbreak{}looker}) over the public Looker API 4.0. The run kept the pushed commit hash, the raw validator response, explore metadata, and the generated SQL for each case (\texttt{results/\allowbreak{}looker/\allowbreak{}2026-\allowbreak{}11-\allowbreak{}24/}); no warehouse query was executed. A control check confirmed that the commit Looker compiled matched the pushed one and that swapping two files in \texttt{r04} changed the generated SQL as expected.

All 11 expectations held, and the cases moved to \texttt{confirmed} with \texttt{basis: [\textquotedbl{}observation\textquotedbl{}]}. In \texttt{r06}, Looker produced the expected SQL but its validator also reported \texttt{Could not find a view named \textquotedbl{}orders\textquotedbl{} to extend}, so that case asserts resolution, not a clean validation. Five probe projects (\texttt{s4-i01b}, \texttt{s4-e01b}, \texttt{s4-r11-dg}, \texttt{s4-r10b}, \texttt{s4-r12b}) sharpened or confirmed the rules of five cases:

\begin{itemize}[leftmargin=1.6em,itemsep=2pt,topsep=3pt]
  \item \textbf{Ordering.} Wildcard matches apply in byte-lexical, case-sensitive ASCII order. Renaming \texttt{b\_\allowbreak{}r.\allowbreak{}view.\allowbreak{}lkml} to \texttt{B\_\allowbreak{}r.\allowbreak{}view.\allowbreak{}lkml} flipped the result (\texttt{s4-i01b}), so \texttt{i01}'s rule text now specifies that order. Because the current fixture uses only lowercase filenames, Table~\ref{tab:3} checks alphabetical order rather than case sensitivity. An extending view inherits refinements on its base whether the refinement is included before or after the extending file (\texttt{s4-e01b}).
  \item \textbf{Merging.} In \texttt{r11}, the minimal base fixture failed validation on an undeclared \texttt{datagroup\_\allowbreak{}trigger}, which itself showed that the refinement's trigger had merged onto the base \texttt{derived\_\allowbreak{}table}. A follow-up probe that declared the datagroup (\texttt{s4-r11-dg}) produced persistent derived table SQL that kept the base \texttt{sql:}.
  \item \textbf{Rejection.} Looker rejected the explore in both \texttt{r10} and \texttt{r12} (HTTP 404) with explicit validator errors, so both cases carry \texttt{invalid\_\allowbreak{}in\_\allowbreak{}looker: true}; the judge accepts a per-view error from a tool but fails any tool that resolves to a forbidden value or exposes \texttt{ghost}. Putting the later refinement before the \texttt{final: yes} file validated cleanly (\texttt{s4-r10b}), so \texttt{final} only blocks refinements that come after it. Adding \texttt{explore: ghost \{\}} to \texttt{r12} (\texttt{s4-r12b}) confirmed that a lone refinement cannot create a view.
\end{itemize}

Finally, 12 cases are sensitive to file order (\texttt{r04}, \texttt{r06}, \texttt{r10}, \texttt{i02}, \texttt{i03}, \texttt{i08}, \texttt{e01}, \texttt{l01}-\texttt{l05}). Their \texttt{case.\allowbreak{}json} declares \texttt{order\_\allowbreak{}variants}, which list pairs of files whose contents the runner exchanges while rewriting \texttt{include:} paths to match (16 pairs in total; \texttt{i02}, \texttt{l02}, \texttt{l04}, and \texttt{l05} declare two each). A tool passes only if it passes in every layout, so a resolver cannot pass by accident of filesystem listing order. Two cases, \texttt{i01} (Dagster) and \texttt{i07} (Dagster and OpenMetadata), remain listing-sensitive for some tools because their expectation follows from the file paths themselves.

\subsubsection{Zero-fill adapter protocol}\label{sec:adapters}

Other commercial catalogs, lineage extractors, and linters also parse LookML, and this study does not aim to cover every one. The built-in adapters focus on four publicly installable offline resolvers with inspectable source code, combining three Python platforms built on \texttt{lkml} with \texttt{node-\allowbreak{}lookml-\allowbreak{}parser} in JavaScript; other tools can plug into the same protocol without modifying the suite (Section~\ref{sec:reuse}).

Adapters must measure the tool rather than patch its gaps. Each Python adapter subclasses \texttt{lookml\_\allowbreak{}conformance.\allowbreak{}adapter.\allowbreak{}Adapter} and implements one method, \texttt{resolve(self, project: Path) -\textgreater{} Mapping[str, ModelOutput]} (registered through the \texttt{lookml\_\allowbreak{}conformance.\allowbreak{}adapters} entry-point group); tools in other languages run as external executables via \texttt{{-}{-}command} or \texttt{adapters.\allowbreak{}json}. Each built-in adapter calls the tool's own user-facing entry point inside an isolated environment (\texttt{.envs/\allowbreak{}\textless{}tool\textgreater{}/}) pinned in \texttt{adapters.\allowbreak{}json}:

\begin{itemize}[leftmargin=1.6em,itemsep=2pt,topsep=3pt]
  \item \textbf{OpenMetadata:} \texttt{BulkLkmlParser} from \texttt{openmetadata-\allowbreak{}ingestion[looker]==\allowbreak{}2.0.5.0}, for both Table~\ref{tab:1} and Table~\ref{tab:3}. The \texttt{openmetadata-\allowbreak{}ingestion} package is source-available under the Collate Community License 1.0; the OpenMetadata server is Apache-2.0. Five cases (\texttt{x01}, \texttt{x02}, \texttt{r09}, \texttt{r11}, \texttt{r13}) are not applicable, because OpenMetadata reads explores from the Looker API and its released view model has no field \texttt{filters}, \texttt{timeframes}, or non-\texttt{sql} \texttt{derived\_\allowbreak{}table} parameters. That leaves 36 cases (37 on versions that keep field \texttt{filters}, which makes \texttt{r09} applicable).
  \item \textbf{DataHub:} \texttt{LookMLSource} from \texttt{acryl-\allowbreak{}datahub[lookml]==\allowbreak{}1.7.0.14} with \texttt{process\_\allowbreak{}refinements=True} and \texttt{emit\_\allowbreak{}reachable\_\allowbreak{}views\_\allowbreak{}only=False}. The adapter runs \texttt{get\_\allowbreak{}workunits()} offline and records the resolved \texttt{LookerView} and \texttt{LookerExplore} objects behind each emitted dataset. The same five cases are not applicable (36 cases).
  \item \textbf{Dagster:} \texttt{build\_\allowbreak{}looker\_\allowbreak{}asset\_\allowbreak{}specs} from \texttt{dagster-\allowbreak{}looker==\allowbreak{}0.29.25}. All 41 cases apply.
  \item \textbf{node-lookml-parser:} \texttt{lookmlParser.\allowbreak{}parseFiles} from \texttt{lookml-\allowbreak{}parser@\allowbreak{}9.1.0} on Node.js 22 with \texttt{modelAssembly: true}, widening the input glob to \texttt{**/*.lkml} (excluding dashboards) so refinements outside \texttt{.view.\allowbreak{}lkml} files are read. It does not extract table lineage, so the five lineage cases are not applicable (36 cases).
\end{itemize}

\texttt{lookml-\allowbreak{}conformance check-\allowbreak{}adapter} runs an adapter on every case and reports any output that breaks the protocol; the same contract is published as a JSON Schema (\texttt{docs/\allowbreak{}adapter-\allowbreak{}output.\allowbreak{}schema.\allowbreak{}json}). A run of all four tools over all 41 cases takes about 10 seconds once the tool environments are installed.

\subsection{Evaluation Across Four Tools}\label{sec:eval}

\subsubsection{Baseline scorecard}\label{sec:scorecard}

\begin{figure}[tbp]
\centering
\includegraphics[width=\textwidth]{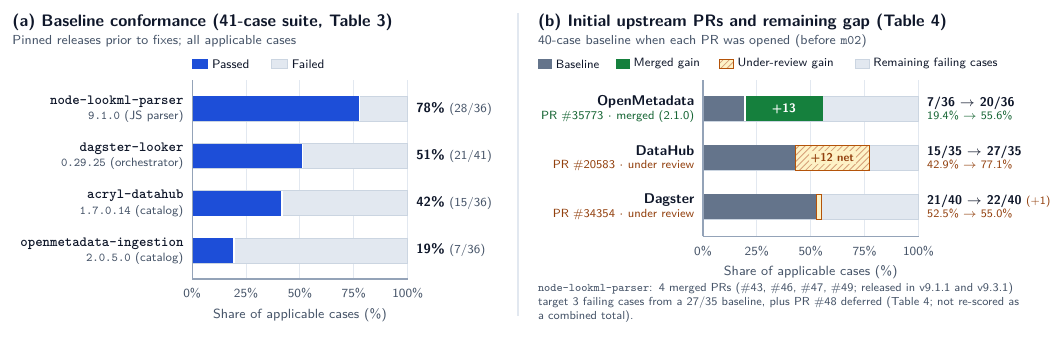}
\caption{(a) Baseline share of applicable cases passed versus failed on the 41-case suite for each pinned release (Table~\ref{tab:3}; percentages round half to even). (b) Conformance shifts and remaining failing cases for the three upstream pull requests scored before and after on the 40-case suite in place when each was opened, prior to \texttt{m02} (Table~\ref{tab:4}); solid green denotes a merged and released fix, and hatched amber denotes a pull request under review on its branch.}
\label{fig:3}
\end{figure}

Table~\ref{tab:3} and Figure~\ref{fig:3}a show the baseline results recorded in \texttt{results/\allowbreak{}latest.\allowbreak{}md}, scored on 2026-11-29 on Linux with each tool's pinned release. The 160 verdicts on the original 40 cases are identical to an earlier run on macOS (2026-10-20); \texttt{m02} adds four.

\begin{table}[tbp]
\centering
\caption[Conformance by category. The most complete resolver passes 78\% of applicable cases; the three catalog and orchestrator tools pass 19\% to 51\%.]{\textbf{Conformance by category. The most complete resolver passes 78\% of applicable cases; the three catalog and orchestrator tools pass 19\% to 51\%.}}
\label{tab:3}
\footnotesize
\setlength{\tabcolsep}{4pt}
\setlength{\aboverulesep}{0pt}
\setlength{\belowrulesep}{0pt}
\renewcommand{\arraystretch}{1.32}
\begin{tabularx}{\textwidth}{@{\hspace{4pt}}l !{\color{white}\vrule width 1.2pt} >{\centering\arraybackslash}X !{\color{white}\vrule width 1.2pt} >{\centering\arraybackslash}X !{\color{white}\vrule width 1.2pt} >{\centering\arraybackslash}X !{\color{white}\vrule width 1.2pt} >{\centering\arraybackslash}X@{\hspace{4pt}}}
\toprule
\multirow{2}{*}[-7pt]{\textbf{Test category (cases)}} & \multicolumn{4}{c}{\rule{0pt}{10pt}\textbf{Applicable cases passed, percent (passed / applicable)}} \\[2pt]
\cmidrule(l){2-5}
\addlinespace[2.5pt]
& \shortstack{{\fontsize{7.2}{8.6}\selectfont\texttt{node-lookml-parser}}\\{\scriptsize\texttt{9.1.0} (JS parser)}} & \shortstack{{\fontsize{7.2}{8.6}\selectfont\texttt{dagster-looker}}\\{\scriptsize\texttt{0.29.25} (orchestrator)}} & \shortstack{{\fontsize{7.2}{8.6}\selectfont\texttt{acryl-datahub}}\\{\scriptsize\texttt{1.7.0.14} (catalog)}} & \shortstack{{\fontsize{7.2}{8.6}\selectfont\texttt{openmetadata-ingestion}}\\{\scriptsize\texttt{2.0.5.0} (catalog)}} \\[3pt]
\midrule
Refinements (14) & \cellcolor{p75}\makebox[2.7em][r]{86\%}\hspace{3pt}\makebox[3.7em][l]{\scriptsize\color{mutedtxt}(12 / 14)} & \cellcolor{p50}\makebox[2.7em][r]{43\%}\hspace{3pt}\makebox[3.7em][l]{\scriptsize\color{mutedtxt}(6 / 14)} & \cellcolor{p25}\makebox[2.7em][r]{27\%}\hspace{3pt}\makebox[3.7em][l]{\scriptsize\color{mutedtxt}(3 / 11)} & \cellcolor{p0}\makebox[2.7em][r]{0\%}\hspace{3pt}\makebox[3.7em][l]{\scriptsize\color{mutedtxt}(0 / 11)} \\
\arrayrulecolor{white}\hline\arrayrulecolor{black}
Includes (9) & \cellcolor{p75}\makebox[2.7em][r]{78\%}\hspace{3pt}\makebox[3.7em][l]{\scriptsize\color{mutedtxt}(7 / 9)} & \cellcolor{p50}\makebox[2.7em][r]{56\%}\hspace{3pt}\makebox[3.7em][l]{\scriptsize\color{mutedtxt}(5 / 9)} & \cellcolor{p25}\makebox[2.7em][r]{33\%}\hspace{3pt}\makebox[3.7em][l]{\scriptsize\color{mutedtxt}(3 / 9)} & \cellcolor{p25}\makebox[2.7em][r]{22\%}\hspace{3pt}\makebox[3.7em][l]{\scriptsize\color{mutedtxt}(2 / 9)} \\
\arrayrulecolor{white}\hline\arrayrulecolor{black}
Lineage (5) & \cellcolor{pna}\textcolor{zerotxt}{\emph{n/a}} & \cellcolor{p50}\makebox[2.7em][r]{60\%}\hspace{3pt}\makebox[3.7em][l]{\scriptsize\color{mutedtxt}(3 / 5)} & \cellcolor{p75}\makebox[2.7em][r]{80\%}\hspace{3pt}\makebox[3.7em][l]{\scriptsize\color{mutedtxt}(4 / 5)} & \cellcolor{p0}\makebox[2.7em][r]{0\%}\hspace{3pt}\makebox[3.7em][l]{\scriptsize\color{mutedtxt}(0 / 5)} \\
\arrayrulecolor{white}\hline\arrayrulecolor{black}
Extends (4) & \cellcolor{p100}\makebox[2.7em][r]{100\%}\hspace{3pt}\makebox[3.7em][l]{\scriptsize\color{mutedtxt}(4 / 4)} & \cellcolor{p50}\makebox[2.7em][r]{50\%}\hspace{3pt}\makebox[3.7em][l]{\scriptsize\color{mutedtxt}(2 / 4)} & \cellcolor{p0}\makebox[2.7em][r]{0\%}\hspace{3pt}\makebox[3.7em][l]{\scriptsize\color{mutedtxt}(0 / 4)} & \cellcolor{p0}\makebox[2.7em][r]{0\%}\hspace{3pt}\makebox[3.7em][l]{\scriptsize\color{mutedtxt}(0 / 4)} \\
\arrayrulecolor{white}\hline\arrayrulecolor{black}
Syntax (3) & \cellcolor{p25}\makebox[2.7em][r]{33\%}\hspace{3pt}\makebox[3.7em][l]{\scriptsize\color{mutedtxt}(1 / 3)} & \cellcolor{p100}\makebox[2.7em][r]{100\%}\hspace{3pt}\makebox[3.7em][l]{\scriptsize\color{mutedtxt}(3 / 3)} & \cellcolor{p100}\makebox[2.7em][r]{100\%}\hspace{3pt}\makebox[3.7em][l]{\scriptsize\color{mutedtxt}(3 / 3)} & \cellcolor{p100}\makebox[2.7em][r]{100\%}\hspace{3pt}\makebox[3.7em][l]{\scriptsize\color{mutedtxt}(3 / 3)} \\
\arrayrulecolor{white}\hline\arrayrulecolor{black}
Constants (2) & \cellcolor{p0}\makebox[2.7em][r]{0\%}\hspace{3pt}\makebox[3.7em][l]{\scriptsize\color{mutedtxt}(0 / 2)} & \cellcolor{p0}\makebox[2.7em][r]{0\%}\hspace{3pt}\makebox[3.7em][l]{\scriptsize\color{mutedtxt}(0 / 2)} & \cellcolor{p100}\makebox[2.7em][r]{100\%}\hspace{3pt}\makebox[3.7em][l]{\scriptsize\color{mutedtxt}(2 / 2)} & \cellcolor{p100}\makebox[2.7em][r]{100\%}\hspace{3pt}\makebox[3.7em][l]{\scriptsize\color{mutedtxt}(2 / 2)} \\
\arrayrulecolor{white}\hline\arrayrulecolor{black}
Explores (2) & \cellcolor{p100}\makebox[2.7em][r]{100\%}\hspace{3pt}\makebox[3.7em][l]{\scriptsize\color{mutedtxt}(2 / 2)} & \cellcolor{p100}\makebox[2.7em][r]{100\%}\hspace{3pt}\makebox[3.7em][l]{\scriptsize\color{mutedtxt}(2 / 2)} & \cellcolor{pna}\textcolor{zerotxt}{\emph{n/a}} & \cellcolor{pna}\textcolor{zerotxt}{\emph{n/a}} \\
\arrayrulecolor{white}\hline\arrayrulecolor{black}
Model scope (2) & \cellcolor{p100}\makebox[2.7em][r]{100\%}\hspace{3pt}\makebox[3.7em][l]{\scriptsize\color{mutedtxt}(2 / 2)} & \cellcolor{p0}\makebox[2.7em][r]{0\%}\hspace{3pt}\makebox[3.7em][l]{\scriptsize\color{mutedtxt}(0 / 2)} & \cellcolor{p0}\makebox[2.7em][r]{0\%}\hspace{3pt}\makebox[3.7em][l]{\scriptsize\color{mutedtxt}(0 / 2)} & \cellcolor{p0}\makebox[2.7em][r]{0\%}\hspace{3pt}\makebox[3.7em][l]{\scriptsize\color{mutedtxt}(0 / 2)} \\
\arrayrulecolor{black}\midrule[0.6pt]
\emph{Basis: documentation (30)} & \cellcolor{p75}\makebox[2.7em][r]{80\%}\hspace{3pt}\makebox[3.7em][l]{\scriptsize\color{mutedtxt}(20 / 25)} & \cellcolor{p50}\makebox[2.7em][r]{47\%}\hspace{3pt}\makebox[3.7em][l]{\scriptsize\color{mutedtxt}(14 / 30)} & \cellcolor{p50}\makebox[2.7em][r]{46\%}\hspace{3pt}\makebox[3.7em][l]{\scriptsize\color{mutedtxt}(12 / 26)} & \cellcolor{p25}\makebox[2.7em][r]{23\%}\hspace{3pt}\makebox[3.7em][l]{\scriptsize\color{mutedtxt}(6 / 26)} \\
\arrayrulecolor{white}\hline\arrayrulecolor{black}
\emph{Basis: observation (11)} & \cellcolor{p75}\makebox[2.7em][r]{73\%}\hspace{3pt}\makebox[3.7em][l]{\scriptsize\color{mutedtxt}(8 / 11)} & \cellcolor{p50}\makebox[2.7em][r]{64\%}\hspace{3pt}\makebox[3.7em][l]{\scriptsize\color{mutedtxt}(7 / 11)} & \cellcolor{p25}\makebox[2.7em][r]{30\%}\hspace{3pt}\makebox[3.7em][l]{\scriptsize\color{mutedtxt}(3 / 10)} & \cellcolor{p25}\makebox[2.7em][r]{10\%}\hspace{3pt}\makebox[3.7em][l]{\scriptsize\color{mutedtxt}(1 / 10)} \\
\arrayrulecolor{black}\midrule[0.8pt]
\cellcolor{sumrow}\textbf{All applicable} & \cellcolor{p75}\makebox[2.7em][r]{\textbf{78\%}}\hspace{3pt}\makebox[3.7em][l]{\scriptsize\textbf{(28 / 36)}} & \cellcolor{p50}\makebox[2.7em][r]{\textbf{51\%}}\hspace{3pt}\makebox[3.7em][l]{\scriptsize\textbf{(21 / 41)}} & \cellcolor{p50}\makebox[2.7em][r]{\textbf{42\%}}\hspace{3pt}\makebox[3.7em][l]{\scriptsize\textbf{(15 / 36)}} & \cellcolor{p25}\makebox[2.7em][r]{\textbf{19\%}}\hspace{3pt}\makebox[3.7em][l]{\scriptsize\textbf{(7 / 36)}} \\
\arrayrulecolor{black}\bottomrule
\end{tabularx}
\par\vspace{4pt}
\begin{minipage}{\textwidth}\scriptsize\raggedright
{\color{codecomment}Pass-rate shading: \swatch{p100}\,100\% \quad \swatch{p75}\,70--99\% \quad \swatch{p50}\,40--69\% \quad \swatch{p25}\,1--39\% \quad \swatch{p0}\,0\% \quad \swatch{pna}\,not applicable.} Percentages round half to even.
\end{minipage}
\end{table}

Of 164 tool-case pairs, 15 are not applicable. Of the 149 applicable verdicts, 71 pass and 78 fail. Five cases pass for every applicable tool (\texttt{r11}, \texttt{i09}, \texttt{x01}, \texttt{x02}, \texttt{p02}). Three cases fail for every tool, covering additive field \texttt{filters:} under refinement (\texttt{r09}), \texttt{final: yes} (\texttt{r10}), and in-place nested includes (\texttt{i02}). Among the three catalog and orchestrator tools, 13 cases have no passing tool (\texttt{r02}, \texttt{r03}, \texttt{r04}, \texttt{r09}, \texttt{r10}, \texttt{r13}, \texttt{r14}, \texttt{i02}, \texttt{i03}, \texttt{e02}, \texttt{e04}, \texttt{m01}, and \texttt{m02}, with \texttt{r09} and \texttt{r13} applicable to Dagster alone).

\subsubsection{Four recurring failure mechanisms}\label{sec:mechanisms}

Tracing the 78 failures into each tool's source shows four mechanisms behind most of them.

\textbf{Refinements dropped in whole or in part (\texttt{r01}-\texttt{r14}).} A Stage-1 parser turns \texttt{view: +orders \{ ... \}} into a block named \texttt{\textquotedbl{}+orders\textquotedbl{}}. Each tool handles that block differently:

\begin{itemize}[leftmargin=1.6em,itemsep=2pt,topsep=3pt]
  \item \emph{OpenMetadata} (baseline) indexed the raw name, turning \texttt{orders} and \texttt{+orders} into two unrelated views. The refinement appeared as its own data model, and the base view kept its old table and fields (0 of 11 applicable refinement cases).
  \item \emph{DataHub} recognized the prefix and merged refined \texttt{dimensions}, \texttt{measures}, and \texttt{dimension\_\allowbreak{}groups} into the base view, but dropped view-level parameters on the refinement (\texttt{sql\_\allowbreak{}table\_\allowbreak{}name}, \texttt{derived\_\allowbreak{}table}, \texttt{extends}). In \texttt{r01} and \texttt{l04} the refined columns therefore stayed attached to the base table (3 of 11).
  \item \emph{Dagster's} merge helper deduplicates list entries by name and keeps the later entry whole, so a field refinement that sets only \texttt{label:} loses its \texttt{type} and \texttt{sql} (\texttt{r07}; also \texttt{r13}, \texttt{e04}).
  \item \emph{\texttt{node-\allowbreak{}lookml-\allowbreak{}parser}} handled overrides and field merges but replaced, rather than appended, a refined measure's \texttt{filters:}, dropping the base filter on \texttt{status} in \texttt{r09} (fixed in PR \texttt{\#46}).
\end{itemize}

\textbf{Ignoring the per-model include graph (\texttt{r02}, \texttt{r03}, \texttt{r14}, \texttt{m01}, \texttt{m02}, \texttt{i05}).} LookML scopes everything to a model. OpenMetadata (\texttt{os.\allowbreak{}walk}) and Dagster (\texttt{Path.\allowbreak{}rglob}) instead scan the repository for \texttt{*.view.\allowbreak{}lkml} files and ignore \texttt{include:}. DataHub does walk each model's include graph, in sorted path order, but loads only \texttt{.view.\allowbreak{}lkml} and \texttt{.explore.\allowbreak{}lkml} files. Three problems follow:

\begin{itemize}[leftmargin=1.6em,itemsep=2pt,topsep=3pt]
  \item \emph{File extensions (\texttt{r02}, \texttt{r14}).} Teams put refinements in \texttt{.layer.\allowbreak{}lkml} or \texttt{.refinements.\allowbreak{}lkml} files, or straight into the model file. All three Python tools skip them. (The other refinement cases keep their refinements in \texttt{.view.\allowbreak{}lkml} files, so \texttt{r02} and \texttt{r14} isolate the file-placement effect.)
  \item \emph{Cross-model collisions (\texttt{r03}, \texttt{m01}, \texttt{m02}).} When two models refine \texttt{orders} differently (\texttt{r03}), one refines it and the other does not (\texttt{m01}), or each includes its own file declaring a view named \texttt{orders} (\texttt{m02}), OpenMetadata and Dagster merge every file into one shared view dictionary, so the last file listed wins. DataHub keeps per-model includes but emits one dataset per view name and keeps the first model in path order.
  \item \emph{Wildcards reaching imported projects (\texttt{i05}).} In Looker, \texttt{include: \textquotedbl{}/**/*.view\textquotedbl{}} matches only the current project; imported projects are reached through \texttt{//\allowbreak{}project\_\allowbreak{}name/\allowbreak{}...}. \texttt{node-\allowbreak{}lookml-\allowbreak{}parser 9.1.0}, Dagster, and DataHub all let leading \texttt{/**} globs descend into \texttt{imported\_\allowbreak{}projects/}. DataHub's leak is masked at baseline (Section~\ref{sec:masking}).
\end{itemize}

\textbf{Deferred references and \texttt{extends:} (\texttt{l01}-\texttt{l05}, \texttt{e01}-\texttt{e04}).} When derived-table SQL contains a \texttt{\$\{view.\allowbreak{}SQL\_\allowbreak{}TABLE\_\allowbreak{}NAME\}} token, \texttt{dagster-\allowbreak{}looker 0.29.25} returns only the referenced view and never parses the SQL, so direct tables in the same query disappear. In \texttt{l03} (\texttt{FROM raw.\allowbreak{}customers ... JOIN \$\{orders.\allowbreak{}SQL\_\allowbreak{}TABLE\_\allowbreak{}NAME\}}), \texttt{raw.\allowbreak{}customers} is lost. OpenMetadata does not flatten \texttt{extends:} in any case. DataHub does follow \texttt{extends:} in \texttt{e01} and \texttt{e02} but fails both because it dropped the refinement's \texttt{sql\_\allowbreak{}table\_\allowbreak{}name} and \texttt{extends}, the same root cause as \texttt{r01}.

\textbf{Parser defects (\texttt{p01}, \texttt{p03}).} Besides the semicolon rewrite in \texttt{p01}, \texttt{node-\allowbreak{}lookml-\allowbreak{}parser 9.1.0} lost fields named \texttt{info} (a dimension) or \texttt{errors} (a measure) inside a view (\texttt{p03}). Both came back without a \texttt{type}, because the names collide with keys the parser uses for its own diagnostics.

\subsubsection{One bug hiding another (DataHub and \texttt{i05})}\label{sec:masking}

Case \texttt{i05} (``A project wildcard include never matches files of an imported project'') shows how one bug can mask another. The model declares \texttt{include: \textquotedbl{}/**/*.view\textquotedbl{}}, \texttt{views/\allowbreak{}orders.\allowbreak{}view.\allowbreak{}lkml} defines \texttt{orders} on \texttt{raw.\allowbreak{}orders}, and \texttt{imported\_\allowbreak{}projects/\allowbreak{}shared/\allowbreak{}views/\allowbreak{}r.\allowbreak{}view.\allowbreak{}lkml} holds \texttt{view: +orders \{ sql\_\allowbreak{}table\_\allowbreak{}name: imported ;; \}}.

Baseline DataHub passes \texttt{i05}, by accident. Its include globber does load the imported refinement, but because DataHub drops \texttt{sql\_\allowbreak{}table\_\allowbreak{}name} on every refinement (\texttt{r01}), the leak has no visible effect. Fixing refinement merging in DataHub turned 13 failing cases green and also turned the leaked file into a live override. As a result, \texttt{i05} flipped from pass to fail (net 15 / 35 to 27 / 35 on the 40 cases then in the suite), pointing straight at the missing \texttt{imported\_\allowbreak{}projects/} filter.

\subsubsection{Upstream validation and remediation}\label{sec:upstream}

Each failing case is a LookML project of at most 29 lines that a maintainer can turn into a patch and a regression test. Using the cases and the root-cause traces above, I filed issues and pull requests against all four projects (Table~\ref{tab:4} and Figure~\ref{fig:3}b).

\begin{table}[htbp]
\centering
\caption[Eight upstream pull requests resulting from suite findings, sorted by outcome (five merged and released, two under review, one deferred; status as of November 29, 2026).]{\textbf{Eight upstream pull requests resulting from suite findings, sorted by outcome (five merged and released, two under review, one deferred; status as of November 29, 2026).}}
\label{tab:4}
\footnotesize
\setlength{\tabcolsep}{4.5pt}
\renewcommand{\arraystretch}{1.22}
\begin{tabularx}{\textwidth}{@{}l >{\raggedright\arraybackslash}p{2.70cm} >{\raggedright\arraybackslash}X >{\centering\arraybackslash}p{2.95cm} >{\raggedright\arraybackslash}p{3.45cm}@{}}
\toprule
\textbf{Project} & \textbf{Pull request / issue} & \textbf{Issue addressed} & \textbf{Suite impact$^{*}$} & \textbf{Status} \\
\midrule
OpenMetadata & PR \href{https://github.com/open-metadata/OpenMetadata/pull/35773}{\texttt{\#35773}} (issue \href{https://github.com/open-metadata/OpenMetadata/issues/35684}{\texttt{\#35684}}; follow-up \href{https://github.com/open-metadata/OpenMetadata/issues/38745}{\texttt{\#38745}}) & Project-wide \texttt{+view} refinement merging & \textbf{+13 cases}\par\textcolor{mutedtxt}{\scriptsize 7/36 $\rightarrow$ 20/36} & \badge{stmergedbg}{stmergedfg}{Merged \& released}\par\vspace{1.5pt}{\scriptsize Oct 26; released in \texttt{2.1.0} (Nov 20)} \\
\addlinespace[3pt]
\texttt{node-\allowbreak{}lookml-\allowbreak{}parser} & PRs \href{https://github.com/fabio-looker/node-lookml-parser/pull/43}{\texttt{\#43}}, \href{https://github.com/fabio-looker/node-lookml-parser/pull/46}{\texttt{\#46}}, \href{https://github.com/fabio-looker/node-lookml-parser/pull/47}{\texttt{\#47}}, \href{https://github.com/fabio-looker/node-lookml-parser/pull/49}{\texttt{\#49}} & Single \texttt{;} in SQL (\texttt{p01}), additive measure \texttt{filters} (\texttt{r09}), imported-project wildcard leak (\texttt{i05}), and additive \texttt{extends} / root \texttt{\$name} & Targets 3 failing cases\par\textcolor{mutedtxt}{\scriptsize (\texttt{p01}, \texttt{r09}, \texttt{i05})} & \badge{stmergedbg}{stmergedfg}{Merged \& released}\par\vspace{1.5pt}{\scriptsize \texttt{v9.1.1} (Oct 12) and \texttt{v9.3.1} (Oct 27)} \\
\addlinespace[2pt]\arrayrulecolor{hairline}\midrule[0.45pt]\arrayrulecolor{black}\addlinespace[2pt]
DataHub & PR \href{https://github.com/datahub-project/datahub/pull/20583}{\texttt{\#20583}} (issue \href{https://github.com/datahub-project/datahub/issues/20582}{\texttt{\#20582}}) & View-level refinement merging and non-\texttt{.view} files & \textbf{+12 net}\par\textcolor{mutedtxt}{\scriptsize 15/35 $\rightarrow$ 27/35}\par\textcolor{mutedtxt}{\scriptsize (+13 fixed, \texttt{i05} exposed)} & \badge{streviewbg}{streviewfg}{Under review} \\
\addlinespace[3pt]
Dagster & PR \href{https://github.com/dagster-io/dagster/pull/34354}{\texttt{\#34354}} & Direct tables alongside \texttt{\$\{view.\allowbreak{}SQL\_\allowbreak{}TABLE\_\allowbreak{}NAME\}} (\texttt{l03}) & \textbf{+1 case}\par\textcolor{mutedtxt}{\scriptsize 21/40 $\rightarrow$ 22/40} & \badge{streviewbg}{streviewfg}{Under review} \\
\addlinespace[2pt]\arrayrulecolor{hairline}\midrule[0.45pt]\arrayrulecolor{black}\addlinespace[2pt]
\texttt{node-\allowbreak{}lookml-\allowbreak{}parser} & PR \href{https://github.com/fabio-looker/node-lookml-parser/pull/48}{\texttt{\#48}} & Fields named \texttt{info} or \texttt{errors} colliding with diagnostic keys (\texttt{p03}) & Targets 1 failing case\par\textcolor{mutedtxt}{\scriptsize (\texttt{p03})} & \badge{stdeferbg}{stdeferfg}{Deferred}\par\vspace{1.5pt}{\scriptsize Next major release (changes output layout)} \\
\bottomrule
\end{tabularx}
\par\vspace{4pt}
\begin{minipage}{\textwidth}\scriptsize\raggedright
$^{*}$Evaluated on the 40-case suite in place when each pull request was opened (before \texttt{m02}). Score shifts were 7 / 36 to 20 / 36 for OpenMetadata (released \texttt{2.0.5.0} had 35 applicable cases; the PR base branch retains field \texttt{filters}, making \texttt{r09} applicable), 15 / 35 to 27 / 35 for DataHub (on branch), and 21 / 40 to 22 / 40 for Dagster (on branch). The \texttt{node-\allowbreak{}lookml-\allowbreak{}parser} pull requests were filed against the 27 / 35 baseline; PR \texttt{\#49} addresses additive \texttt{extends} and root \texttt{\$name} handling beyond the three failing cases. After the November 29 cutoff, \texttt{lookml-\allowbreak{}parser} \texttt{10.0.0} (released December 3, PR \texttt{\#55}) resolved \texttt{p03} while PR \texttt{\#48} remained open, and DataHub PR \texttt{\#20583} received maintainer review on December 11 (changes requested; updated on branch and not re-scored here).
\end{minipage}
\end{table}

The merged OpenMetadata fix stops indexing refinement blocks as views and merges them project-wide; on the earlier differential run archived in \texttt{study/\allowbreak{}RESULTS.\allowbreak{}md}, it removed all 211 standalone \texttt{+view} data models (155 to 0 in Mozilla). Per-model scoping, which \texttt{r03} and \texttt{m01} require, is tracked separately in issue \texttt{\#38745}. Each merged pull request adds regression tests derived from the suite's cases, keeping these behaviors covered in upstream CI. Even with these patches applied (on the 40-case baseline), 16 of 36 applicable cases remain failing in OpenMetadata, 8 of 35 in DataHub (including the newly exposed \texttt{i05}), and 18 of 40 in Dagster, so one-off fixes do not replace shared, ongoing conformance testing (Section~\ref{sec:reuse}).

\subsection{Quality Control}\label{sec:qc}

The repository's CI (GitHub Actions, Ubuntu, Python 3.10 and 3.13) runs \texttt{ruff} lint and format checks, \texttt{mypy}, the unit tests under \texttt{pytest {-}{-}cov}, and two consistency checks that regenerate \texttt{CASES.\allowbreak{}md} and the website data from the case files and fail on any difference (\texttt{catalog {-}{-}check}, \texttt{site {-}{-}check}). The unit suite has 429 tests covering the case format, the judge, order variants, citation normalization, the CLI, and the adapter protocol. The three Python tool adapters are excluded from unit coverage; 16 integration tests, run locally against the pinned tool versions, cover them and reproduce Table~\ref{tab:3}. A separate weekly workflow runs \texttt{check-\allowbreak{}citations} against the live documentation, and Section~\ref{sec:basis} describes the live Looker check.

To verify an installation:

\begin{lstlisting}[style=codeblock]
git clone https://github.com/looker-open-source/lookml-conformance && cd lookml-conformance
pip install -e .
lookml-conformance validate        # every case.json follows the case format
lookml-conformance setup dagster   # install one pinned tool into .envs/
lookml-conformance run --adapter dagster
\end{lstlisting}

The last command prints one line per case and exits with status 1, because some cases fail. Dagster should pass 21 of 41, matching Table~\ref{tab:3}; \texttt{i01} depends on directory listing order, so on another filesystem the count can differ by one.

\subsection{Threats to Validity and Limitations}\label{sec:threats}

\begin{enumerate}[leftmargin=1.8em,itemsep=2.5pt,topsep=3pt]
  \item \textbf{One Looker release.} The documentation leaves 11 of the 41 rules open, and their expectations rest on what Looker 26.24.0 did with a BigQuery connection. These 11 cases probe undocumented boundary conditions (for example, \texttt{r06} resolves while returning a validator message), so a later release could change them, and only Looker 26.24.0 was tested. The live run covered the control case, the 11 observation-based cases in all their file layouts, and the probes; it did not re-run the 30 documentation-based cases, and the imported-project cases (\texttt{i05}-\texttt{i07}) need a second Looker project that the adapter does not yet set up. Tables~\ref{tab:2} and~\ref{tab:3} keep the two bases separate, and the Looker adapter can append new observations if future releases are checked.
  \item \textbf{A filtered sample.} Table~\ref{tab:1} is a purposive sample of organizations whose live explores use Stage-2 constructs, selected by provenance and maturity rules (Section~\ref{sec:selection}) whose thresholds are judgment calls. The 12.6\% figure is prevalence among public repositories. Most commercial LookML lives in private Git hosting, so public codebases skew toward open-by-default organizations and consultancies. Twelve of the 22 codebases have a single resolved model, so one wrong view moves that organization's model rate from 0\% to 100\%, and two codebases hold 76.7\% of the Stage-2 views (Section~\ref{sec:method-results}). Table~\ref{tab:1} therefore reports organizations affected and per-organization means next to pooled counts.
  \item \textbf{The corpus oracle.} Table~\ref{tab:1} compares tools against \texttt{node-\allowbreak{}lookml-\allowbreak{}parser 9.1.0}, which itself fails 8 suite cases. I corrected the two of its gaps that the suite documents (constants and the \texttt{;} rewrite) and inspected SQL discrepancies by hand, but a defect shared by the oracle and a tool would go unseen. The conformance suite exists to remove that dependency.
  \item \textbf{Textual comparison.} Table~\ref{tab:1} compares upstream SQL as text and fields as name sets. OpenMetadata's fields are compared without dimension groups, which its released view model cannot hold, and DataHub's lineage-oriented SQL rewrites are switched off. Both choices favor the tools; without them, OpenMetadata would also miss the dimension-group columns of every Stage-1 view that declares one, and DataHub's rendered Liquid templates would not match the unrendered reference.
  \item \textbf{Design choices versus bugs.} Not every divergence from Looker is a defect. OpenMetadata deliberately records \texttt{view: child \{ extends: [parent] \}} as a lineage edge and keeps only the child's own fields; \texttt{extends:} is the primary construct for 205 of the 906 Stage-2 views (plus 10 constant-primary views that also use \texttt{extends:} with constants substituted cleanly, of which 9 diverge only on \texttt{extends:} and 1 extends a refined parent) and is the sole divergence in 13 of the 22 organizations (Section~\ref{sec:method-results}). The suite measures fidelity to Looker's resolved model, and maintainers who vendor the cases can mark intentional departures as expected failures.
  \item \textbf{Environment.} Tables~\ref{tab:1} and~\ref{tab:3} use the same pinned releases. Table~\ref{tab:3} was produced on Linux; its 160 verdicts on the original 40 cases match an earlier macOS run. Order variants protect the 12 order-sensitive cases, but \texttt{i01} and \texttt{i07} can still resolve differently on another filesystem.
\end{enumerate}

\section{Availability}\label{sec:availability}

\smallskip\noindent\textbf{Operating system.}\ 
Linux and macOS (pure Python core; tool adapters assume POSIX virtual-environment paths).

\smallskip\noindent\textbf{Programming language.}\ 
Python \texttt{\textgreater{}=3.10} (runner, judge, citation checker, and Python adapters); JavaScript on Node.js (the \texttt{node-\allowbreak{}lookml-\allowbreak{}parser} adapter, tested with Node.js 22).

\smallskip\noindent\textbf{Additional system requirements.}\ 
None for the runner and unit tests. Reproducing the four-tool scorecard needs network access once, to install each pinned tool into its own environment under \texttt{.envs/} (\texttt{lookml-\allowbreak{}conformance setup}, which uses \texttt{uv} or \texttt{venv} and \texttt{npm}).

\smallskip\noindent\textbf{Dependencies.}\ 
The \texttt{lookml-\allowbreak{}conformance} package has no runtime dependencies beyond the Python standard library. Development tools (\texttt{pytest}, \texttt{pytest-cov}, \texttt{ruff}, \texttt{mypy}, \texttt{jsonschema}) are optional. Adapters install pinned versions of \texttt{openmetadata-\allowbreak{}ingestion[looker]}, \texttt{acryl-\allowbreak{}datahub[lookml]}, \texttt{dagster-\allowbreak{}looker}, and \texttt{lookml-\allowbreak{}parser}.

\smallskip\noindent\textbf{List of contributors.}\ 
Joseph Axisa: design, implementation, test cases, and maintenance.

\smallskip\noindent\textbf{Software location.}\par\nopagebreak\vspace{1pt}
\noindent\emph{Archive}
\begin{itemize}[leftmargin=1.6em,itemsep=0.5pt,topsep=1.5pt,parsep=0pt]
  \item \textbf{Name:} Zenodo
  \item \textbf{Persistent identifier:} \url{https://doi.org/10.5281/zenodo.25309485}
  \item \textbf{Licence:} Apache License 2.0
  \item \textbf{Publisher:} Joseph Axisa
  \item \textbf{Version published:} \texttt{0.1.0}
  \item \textbf{Date published:} 2026-12-02
\end{itemize}

\smallskip\noindent\emph{Code repository}
\begin{itemize}[leftmargin=1.6em,itemsep=0.5pt,topsep=1.5pt,parsep=0pt]
  \item \textbf{Name:} GitHub
  \item \textbf{Persistent identifier:} \url{https://github.com/looker-open-source/lookml-conformance}
  \item \textbf{Licence:} Apache License 2.0
  \item \textbf{Date published:} 2026-11-20
\end{itemize}

\smallskip\noindent\textbf{Language.}\ 
English.

\section{Reuse Potential}\label{sec:reuse}

\texttt{lookml-\allowbreak{}conformance} supports four kinds of reuse.

\begin{enumerate}[leftmargin=1.8em,itemsep=2.5pt,topsep=3pt]
  \item \textbf{New adapters.} Maintainers of other catalogs and linters (for example Atlan, or an in-house lineage extractor) can scaffold an adapter with \texttt{lookml-\allowbreak{}conformance new-\allowbreak{}adapter \textless{}name\textgreater{}}, check its output with \texttt{lookml-\allowbreak{}conformance check-\allowbreak{}adapter {-}{-}adapter \textless{}name\textgreater{}} (or \texttt{{-}{-}command \textquotedbl{}\textless{}cmd\textgreater{}\textquotedbl{}} for a tool in another language), and register a Python adapter through the \texttt{lookml\_\allowbreak{}conformance.\allowbreak{}adapters} entry-point group without changing the suite.
  \item \textbf{Vendoring fixtures into upstream CI.} Each case is a directory of \texttt{.lkml} files plus a JSON file, so projects in any language (Python, Java, TypeScript, Go, Rust) can copy \texttt{cases/} into their own regression tests without depending on the Python runner.
  \item \textbf{A template for other declarative languages.} Separating single-file parsing from project resolution, and pairing each test with a machine-checked documentation quote, carries over to other ecosystems that rely on prose specifications and offline resolvers, such as dbt MetricFlow semantic models and multi-file OpenAPI documents joined by \texttt{\$ref}.
  \item \textbf{Empirical software-engineering and lineage research.} Researchers studying differential testing, specification drift, or automated metadata lineage can run the pinned fixtures and machine-checked documentation quotes as a reproducible benchmark. Where public-sector, healthcare, non-profit, or commercial organizations (sectors represented in Table~\ref{tab:1}) run offline catalogs over LookML, accurate cross-file resolution governs the fidelity of their lineage metadata.
\end{enumerate}

Questions, bug reports, and new cases go through the GitHub issue tracker; \texttt{CONTRIBUTING.\allowbreak{}md} describes the case format and the review process.

\section*{Acknowledgements}

The author thanks the maintainers of OpenMetadata, DataHub, Dagster, and \texttt{node-\allowbreak{}lookml-\allowbreak{}parser} for reviewing and merging the upstream fixes.

\section*{Funding Statement}

This work received no external grant funding.

\section*{Competing Interests}

The author is a Software Engineer at Google LLC working on Looker and has no affiliation with or financial interest in OpenMetadata (Collate), DataHub (Acryl Data), or Dagster (Dagster Labs). \texttt{node-\allowbreak{}lookml-\allowbreak{}parser} is written and maintained by Fabio Beltramini, a Google colleague with whom the author co-created the LAMS linter~\cite{beltramini2026lams}; the author is listed as a contributor and npm maintainer of \texttt{lookml-\allowbreak{}parser} (alongside Looker and Google npm accounts) and has contributed to it, including the four merged pull requests in Table~\ref{tab:4}. The suite evaluates all four tools against publicly documented LookML rules (\url{https://docs.cloud.google.com/looker/docs}), responses from a Looker 26.24.0 instance through the public Looker API, and public non-Google GitHub repositories. It contains no Google-internal code, telemetry, or non-public product behavior.

\end{document}